\documentclass[lettersize,journal]{IEEEtran}
\usepackage{amsmath}
\usepackage{array,color,url}
\usepackage{pifont} 
\usepackage[ruled,linesnumbered]{algorithm2e}
\usepackage{indentfirst}
\usepackage{algpseudocode}
\usepackage{tabu}
\usepackage{amsthm,amsmath,amsfonts,amssymb}
\usepackage{bm}
\usepackage{bbm}
\usepackage{graphicx}
\usepackage{float}
\usepackage{epsfig}
\usepackage{epstopdf}
\usepackage{subfigure}
\usepackage{color,xcolor}
\usepackage{comment}
\usepackage{booktabs}
\usepackage{multirow}
\usepackage{url}
\usepackage{caption}
\usepackage{verbatimbox}
\usepackage{comment}
\usepackage{diagbox}
\usepackage{enumitem}
\usepackage{setspace}
\usepackage[explicit]{titlesec}
\setlist[itemize]{leftmargin=*}
\usepackage{color}
\usepackage{makecell}
\usepackage{hyperref}
\newtheorem{definition}{Definition}

\newtheorem{property}{Property}

\usepackage{tcolorbox}
\tcbuselibrary{breakable}
\begin{document}
\bstctlcite{MyBSTcontrol}

\title{Data Poisoning Attacks and Defenses to Local Differential Privacy Protocols: A Survey}

\author{Xinyu~Li, Xuebin~Ren*, Shusen~Yang, Qing~Han, Kaijia~Lei, Haofeng~Wang

%\thanks{Recived 10 Feb 2026; revised 26 Jul 2026; accepted 29 Aug 2026. This work was supported in part by the Central Guidance for Local Science and Technology Development Fund Project under Grant 202507AC04003; in part by the National Natural Science Foundation of China under Grants 62172329, 61772410, and 61802298. (Corresponding author: Xuebin Ren.)}
\thanks{X. Li, X. Ren, K. Lei, and H. Wang are with the School of Computer Science and Technology, Xi’an Jiaotong University, Xi’an 710049, China, and also with the National Engineering Laboratory for Big Data Analytics (NEL-BDA), Xi’an Jiaotong University, Xi’an 710049, China. Emails: 2213311049@stu.xjtu.edu.cn, xuebinren@mail.xjtu.edu.cn, pipijia22@stu.xjtu.edu.cn, hfwang@stu.xjtu.edu.cn}
\thanks{S. Yang is with the National Engineering Laboratory for Big Data Analytics (NEL-BDA), Xi’an Jiaotong University, Xi’an 710049, China, and also with the Ministry of Education Key Lab for Intelligent Networks and Network Security (MOE KLINNS Lab), Xi’an Jiaotong University, Xi’an 710049, China. Email: shusenyang@mail.xjtu.edu.cn.}
\thanks{Q. Han is with the School of Mathematics and Statistics, Xi’an Jiaotong University, Xi’an 710049, China, and also with the National Engineering Laboratory for Big Data Analytics (NEL-BDA), Xi’an Jiaotong University, Xi’an 710049, China. Email: qinghan@xjtu.edu.cn.}
\thanks{*Corresponding author: Xuebin Ren.}
}

% The paper headers
\markboth{Journal of \LaTeX\ Class Files,~Vol.~14, No.~8, August~2021}%
{Shell \MakeLowercase{\textit{et al.}}: A Sample Article Using IEEEtran.cls for IEEE Journals}

%\IEEEpubid{0000--0000/00\$00.00~\copyright~2021 IEEE}
% Remember, if you use this you must call \IEEEpubidadjcol in the second
% column for its text to clear the IEEEpubid mark.

\maketitle

\begin{abstract}

Massive data collection and analysis are essential for modern intelligent systems, yet they also introduce significant privacy risks for individual users. To address privacy concerns, various privacy paradigms have been proposed. Particularly, Differential Privacy (DP) has emerged as the \textit{de facto} standard for privacy preservation due to its rigorous mathematical guarantee. Among the variants of differential privacy, Local Differential Privacy (LDP) enables massive sensitive data collection and analysis without any trusted aggregator, thus having been widely deployed by large corporations. However, LDP's decentralized architecture remains vulnerable to data poisoning attacks, where an attacker can disrupt LDP estimates by injecting fake users to report falsified data. 
Despite the growing threat, a systematic understanding of these vulnerabilities and their corresponding defenses is still lacking. In this paper, we provide a comprehensive review of the latest progress in data poisoning attacks and defenses to LDP protocols. We establish a comprehensive problem formulation for LDP poisoning attacks and taxonomize existing literature into untargeted, targeted, and fine-grained categories based on different attack goals. For each category, we distill key insights and identify specific open problems. Furthermore, we identify general open problems for both poisoning attacks and their countermeasures. Finally, we discuss potential future research directions to guide subsequent studies on the robustness of LDP protocols against data poisoning.

\end{abstract}


\section{Introduction}
The rapid advancement of artificial intelligence (AI) depends on the collection and analysis of large-scale datasets. For example, supervised learning models require vast amounts of labeled data to establish input-output mappings~\cite{krizhevsky2017imagenet,sutskever2014sequence,drucker1999support}, while unsupervised methods leverage massive data to discover complex latent patterns  and structures~\cite{jain1999data,krizhevsky2009learning,erhan2010does,chandola2009anomaly}. The effectiveness of an AI model is directly determined by the scale and variety of its training data. This dependence is particularly evident in modern foundational models. For instance, Vision Language Models (VLMs) rely on diverse multimodal data to achieve cross-domain capabilities, while an algorithm's ability to generalize depends on how comprehensively its training data represents real-world distributions~\cite{zhang2024vision,liu2021towards}.
Collecting extensive and high-quality data has become a fundamental requirement for advancing AI technology.

However, the extensive collection of data also introduces severe threats to individual privacy.  
For instance, ubiquitous smart devices equipped with various sensors (e.g., GPS, biometric, and environmental sensors) can continuously and passively collect users' information regarding spatio-temporal behaviors, social interactions, and physiological states.
This sensitive data is often transmitted to centralized aggregators through processes that lack transparency, potentially exposing users to unauthorized profiling, identity linkage, and data breaches~\cite{zhou2013identity}. 
To mitigate these concerns, robust legal frameworks have been established globally to regulate data handling. Notable examples include the European Union's General Data Protection Regulation (GDPR)~\cite{GDPR}, California Consumer Privacy Act (CCPA)~\cite{CCPA}, China's Personal Information Protection Law (PIPL)~\cite{PIPA}, and the UK's Data (Use and Access) Act 2025~\cite{UKDataLaw}.

Complementing legal regulations, technical solutions for privacy protection have also advanced significantly. Current research encompasses cryptographic methods (e.g., homomorphic encryption~\cite{gentry2009fully,martins2017survey,yi2014homomorphic,acar2018survey}), distributed architectures (e.g., federated learning~\cite{ren2024belt,liu2024vertical,li2020federated,yang2019federated}), and perturbation-based paradigms like Differential Privacy (DP). Among these, differential privacy has emerged as the \textit{de facto} standard for privacy preservation due to its rigorous mathematical framework for bounding information leakage~\cite{Dwork-405}. 
A prevalent implementation of DP is Centralized Differential Privacy (CDP). By injecting calibrated noise into the raw data, CDP masks the contribution of any individual record while still enabling accurate statistical analysis across the entire dataset. Although straightforward to deploy, CDP relies on a trusted aggregator to apply such noise~\cite{duchi2013local,duchi2014privacy,kasiviswanathan2011can}. This reliance introduces a critical security bottleneck. If the aggregator is compromised by cyberattacks, the unperturbed raw data could be directly exposed, completely nullifying the privacy guarantees and endangering user confidentiality.

\begin{figure*}[t]
    \centering
    \includegraphics[width=0.88\linewidth]{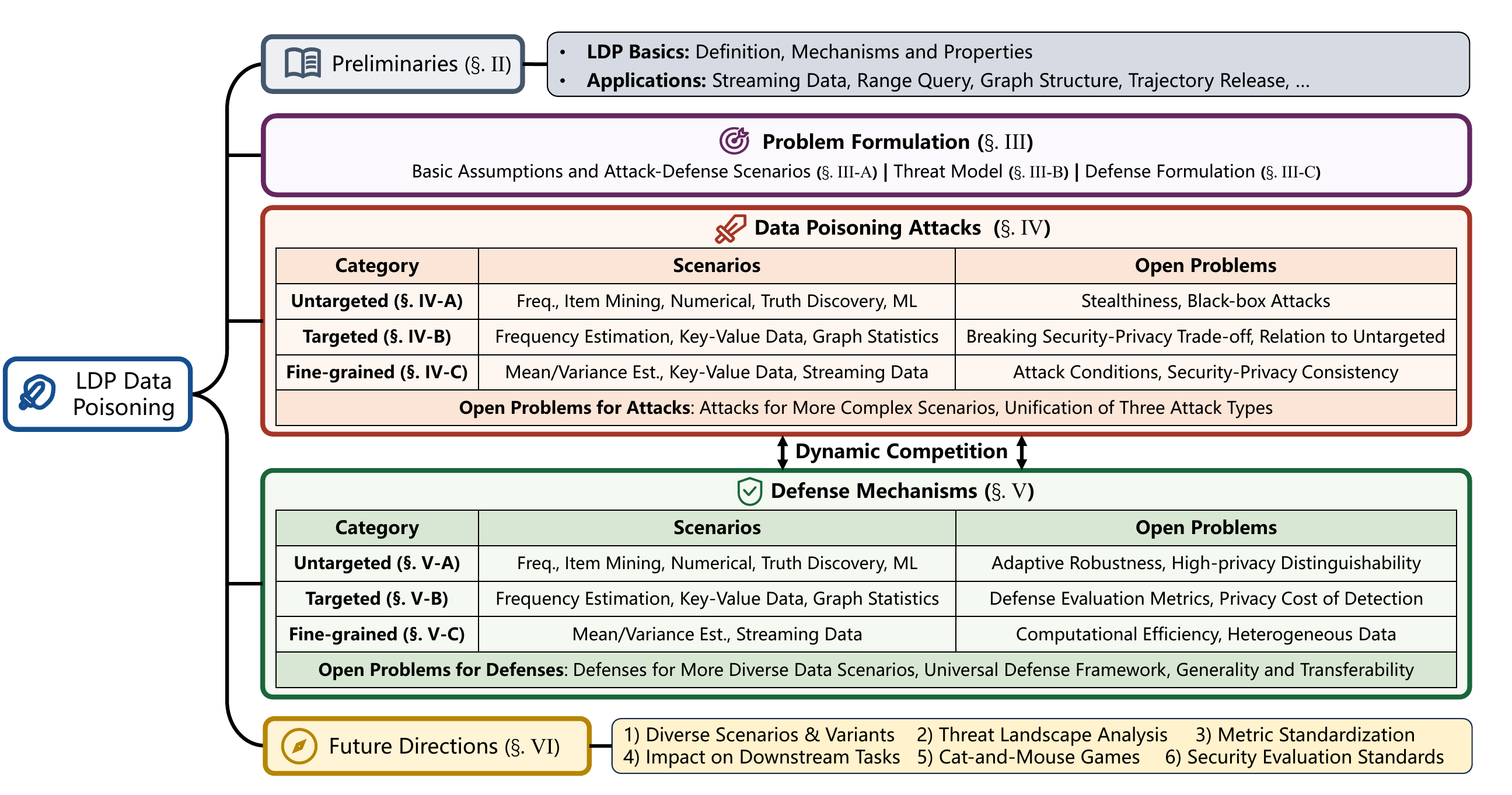} %\vspace{-2mm}
    \caption{Overview of this paper. 
    We first present the preliminaries of LDP in Sec.~\ref{Sec:Differential Privacy}. 
    We then provide a problem formulation for data poisoning attacks to LDP protocols in Sec.~\ref{Sec:Problem Formulation}.
    We systematically review LDP data poisoning attacks and corresponding defenses in Sec.~\ref{sec:Data Poisoning Attacks in LDP Protocols} and Sec.~\ref{sec:Defenses against Data Poisoning Attacks}, respectively. Specifically, we classify existing works into untargeted, targeted, and fine-grained categories based on attack goals, and within each category, we review the attacks and defenses across various statistical scenarios. Furthermore, we identify open problems for both specific categories and the entire field. 
    Finally, we propose future directions in Sec.~\ref{Sec:Research Challenges and Future Directions}.}
    \label{fig:paper}%\vspace{-5mm}
\end{figure*}

To address the risks associated with a trusted aggregator in CDP, Local Differential Privacy (LDP) has emerged as a compelling new paradigm. 
In a typical LDP workflow, each user first perturbs their sensitive data at the local client and then sends the randomized results to the aggregator. After receiving users' perturbed data, the aggregator derives the estimates and publishes the results.
This process ensures that raw data never leaves the user device, thus eliminating the requirement for a trusted central aggregator and circumventing the data leakage risks inherent in centralized models. Currently, LDP has gained significant interest in both academia~\cite{Wang2017LocallyDPFE,wang2018locally,ye2019privkv} and industry~\cite{Erlingsson2014RAPPORRA,AppleDP,ding2017collecting}. For example, Google's RAPPOR system~\cite{Erlingsson2014RAPPORRA} utilizes LDP mechanisms to collect Chrome browser usage data without compromising individual user records. Microsoft~\cite{ding2017collecting} integrated LDP protocols into Windows systems for collecting application usage records. Apple~\cite{AppleDP} employs LDP for iOS keyboard word frequency estimation, enabling Emoji recommendation without uploading users' raw data.

Despite these privacy advantages, the distributed architecture of LDP creates an exploitable surface for data poisoning attacks~\cite{cheu2021manipulation, Cao2021poisonFE, Li2023Finegrained}. Specifically, an attacker can inject fake users into the protocol or compromise genuine ones to submit meticulously crafted malicious data to the aggregator. Because LDP requires all users to submit perturbed reports, malicious data can effectively mask itself as a legitimate privacy report. Specifically, as long as the malicious data falls within the valid perturbation range of the protocol, the aggregator cannot distinguish whether it is a result of privacy-preserving randomization or a deliberate attempt to bias the results. When the aggregator utilizes the received data for LDP estimation, the malicious part will cause the final estimates to deviate from the ground truth.
For instance, in an LDP-based web recommendation system~\cite{Cao2021poisonFE}, an attacker can manipulate fake users to report frequent visits to a phishing website. Under the mask of LDP noise, these forged reports are blended with genuine user data, artificially inflating the site's popularity and increasing its probability of being recommended to innocent users. Such attacks can not only lead to direct harm like financial losses but also erode public trust in LDP systems.

To safeguard LDP systems, various defense mechanisms against data poisoning have been proposed~\cite{sun2024ldprecover,huang2024ldpguard,wang2025gfd,zhao2025attack}. These studies primarily focus on identifying and eliminating malicious data injected by fake users to ensure that the recovered estimates remain as close as possible to the ground truth. 
For example, while individual malicious reports may mimic legitimate privacy noise, they collectively induce statistical patterns that deviate from the expected distribution. By leveraging anomaly detection techniques~\cite{Wu2022poisonKey}, the aggregator can pinpoint these subtle deviations to filter out malicious data before aggregation. This cleansing process allows the system to derive results based exclusively on reliable data from genuine users, thereby restoring the protocol's utility.
The resulting reliability provided by these defense methods not only establishes a solid theoretical foundation for LDP security but also paves the way for the secure deployment of LDP-based applications in diverse real-world scenarios.
In recent years, the research community has witnessed numerous studies on data poisoning attacks and their corresponding defenses in LDP settings~\cite{Cao2021poisonFE,Wu2022poisonKey,Li2023Finegrained,tong2024data,sun2024ldprecover,huang2024ldpguard,wang2025gfd,zhao2025attack}.
However, all these studies are limited to task-specific scenarios, such as frequency or mean/variance estimation. The lack of a unified perspective makes it difficult to grasp the overarching security principles that apply across different LDP scenarios. To address this gap, a systematic investigation is crucial. Such a review can not only help researchers distill and understand the core ideas of the field but also provide a clear roadmap for future exploration.

While numerous surveys have explored DP~\cite{wang2020comprehensive,xiong2020comprehensive,yang2024local,desfontaines2020sok,tschantz2020sok,wang2023sok,dibia2024sok,raab2025sok,yang2017survey,hassan2019differential,wang2018privacy,wang2015review,machanavajjhala2017differential} and data poisoning~\cite{wan2024data,wang2022defense,nguyen2024manipulating,zhang2025sok,chaalan2024path,wang2022threats,sharma2023sok,cina2023wild}, none specifically focuses on their intersection, i.e., data poisoning within LDP protocols. On one hand, existing DP surveys primarily emphasize data utility in various statistical estimations~\cite{wang2020comprehensive,xiong2020comprehensive}, communication efficiency~\cite{wang2018privacy}, and diverse applications~\cite{hassan2019differential}, largely neglecting the security vulnerabilities of LDP mechanisms. On the other hand, existing data poisoning literature remains heavily centered on machine learning domains~\cite{nguyen2024manipulating,fang2018poisoning,wu2023influence,fang2020influence}. These reviews predominantly investigate threats and countermeasures in centralized/federated learning~\cite{tian2022comprehensive,wan2024data} and recommender systems~\cite{nguyen2024manipulating}, completely ignoring attacks and defenses tailored for LDP protocols.
To the best of our knowledge, this is the first comprehensive survey dedicated to investigating data poisoning attacks and their corresponding defenses specifically for LDP protocols.

In this paper, we provide a comprehensive review of recent advancements in data poisoning attacks and defenses for LDP protocols. We begin by outlining the fundamental definitions, basic mechanisms, and the applications of LDP. We then establish a comprehensive problem formulation for data poisoning attacks to LDP protocols. Subsequently, we provide a detailed analysis of existing attack and defense methodologies, synthesizing the current state of research and identifying critical open problems in this field. Finally, we identify promising future research directions. Specifically, the key contributions of this paper are summarized as follows:

\begin{itemize}
    \item We establish a unified problem formulation of data poisoning in LDP protocols, formalizing the structural frameworks for both attacks and defenses while characterizing their respective attributes and fundamental goals.

    \item We taxonomize existing attacks into untargeted, targeted and fine-grained attacks according to their different attack goals. Based on this framework, we analyze attack methods across diverse data scenarios and identify specific open problems for each category, as well as general open problems for LDP data poisoning attacks.

    \item Corresponding to the attack taxonomy, we categorize existing defense mechanisms into those defending against untargeted, targeted, and fine-grained attacks. We present recent progress in defenses against LDP poisoning and identify unresolved open problems for each defense category and for LDP poisoning countermeasures in general.

    \item We identify future research directions to guide subsequent studies on the robustness of LDP protocols against data poisoning attacks.
    
\end{itemize}

The roadmap of this paper is as follows. 
Sec.~\ref{Sec:Differential Privacy} presents the preliminary knowledge of LDP. 
Sec.~\ref{Sec:Problem Formulation} provides a unified problem formulation for poisoning attacks to LDP protocols. 
Sec.~\ref{sec:Data Poisoning Attacks in LDP Protocols} and Sec.~\ref{sec:Defenses against Data Poisoning Attacks} review the design of poisoning attacks and corresponding defenses, respectively.
Sec.~\ref{Sec:Research Challenges and Future Directions} outlines future research directions. 
Finally, Sec.~\ref{Sec:Conclusion} concludes the paper. 
Figure~\ref{fig:paper} summarizes the paper’s overall structure.

\section{Preliminaries: Differential Privacy}\label{Sec:Differential Privacy}

LDP is a privacy-preserving framework extended from CDP. Unlike CDP, LDP does not rely on a trusted aggregator. 
In this section, we first introduce the concept of CDP, then formally define LDP and elaborate on its properties and applications. 

\begin{figure}[htbp]
%\vspace{-2mm}
    \centering
    \includegraphics[width=0.85\linewidth]{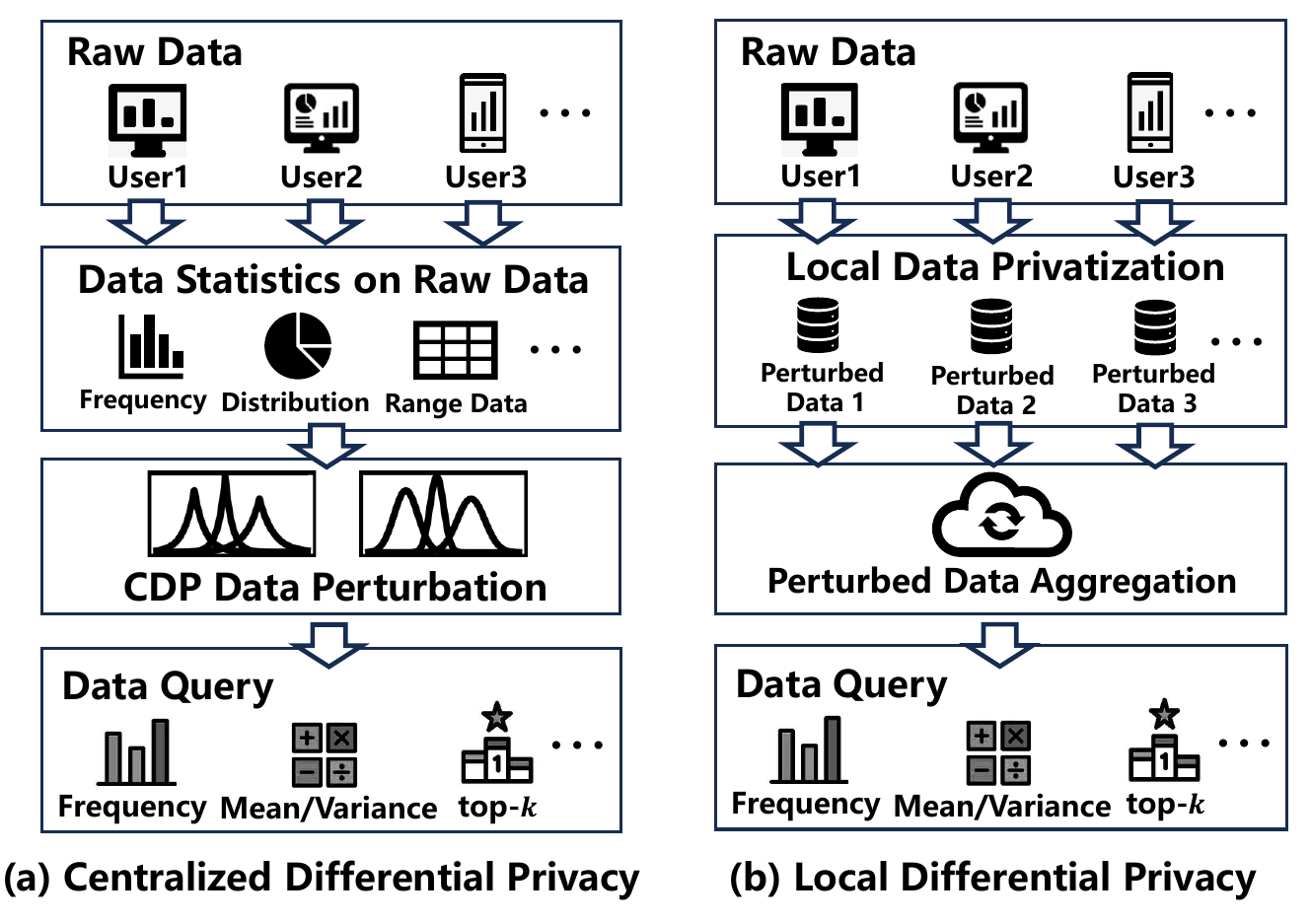}%\vspace{-1mm}
    \caption{Centralized Differential Privacy vs. Local Differential Privacy}
    \label{fig:CDPvsLDP}%\vspace{-3mm}
\end{figure}

\subsection{Centralized Differential Privacy}
Centralized Differential Privacy (CDP) aims to make query results nearly indistinguishable regardless of whether any specific record is included in the dataset $D$. It ensures that even an adversary with extensive background knowledge cannot reliably infer an individual's sensitive information from the query outputs.
Formally, the definition of CDP is as follows:

\begin{definition}[Centralized Differential Privacy~\cite{Dwork-405}]\label{def:CDP}
    Given a user dataset $D$ and its adjacent dataset $D'$ differing by at most one record, a privacy algorithm $\mathcal{M}$ satisfies $\epsilon$-Centralized Differential Privacy ($\epsilon\geq0$) if and only if
    \begin{align}
        \forall y \in R(\mathcal{M}),~\Pr[\mathcal{M}(D)=y]\leq e^\epsilon\Pr[\mathcal{M}(D')=y],
    \end{align}
    where $R(\mathcal{M})$ denotes the output range of algorithm $\mathcal{M}$. 
\end{definition}

Definition~\ref{def:CDP} shows that CDP probabilistically limits the influence of a single record on the algorithm's output. By bounding the output distribution shift between adjacent datasets, CDP prevents adversaries from detecting the presence of a particular user. The privacy budget $\epsilon$ governs this bound; a smaller $\epsilon$ represents a tighter constraint, thereby providing stronger privacy protection.

Centralized Differential Privacy relies on the assumption of a trusted aggregator. As shown in Figure~\ref{fig:CDPvsLDP}(a), users upload their raw data directly to the aggregator, trusting it to manage the information. The aggregator then applies CDP-compliant algorithms to process queries and release the estimated results.

\subsection{Local Differential Privacy}
Unlike CDP, LDP enables users to privatize data before submission. This fundamentally eliminates the reliance on trusted aggregators.

\subsubsection{Definition of Local Differential Privacy}
 
As shown in Figure~\ref{fig:CDPvsLDP}(b), LDP shifts the privatization process to the user side, where data is perturbed locally before being sent to the aggregator. The aggregator only performs aggregation on the received data and publishes the results. Consequently, LDP eliminates the need for a trusted central authority. The formal definition of LDP is as follows:

\begin{definition}[Local Differential Privacy~\cite{duchi2013local}]\label{def:LDP}
    Given arbitrary user records $v_1$ and $v_2$, a privacy algorithm $\mathcal{M}$ satisfies $\epsilon$-Local Differential Privacy ($\epsilon\geq0$) if and only if
    \begin{align}
        \forall y\in R(\mathcal{M}),~\Pr[\mathcal{M}(v_1)=y]\leq e^\epsilon\Pr[\mathcal{M}(v_2)=y],
    \end{align}
    where $R(\mathcal{M})$ denotes the output range of algorithm $\mathcal{M}$. 
\end{definition}

According to Definition~\ref{def:LDP}, LDP constrains the similarity of any two input records in the output space, ensuring an adversary cannot effectively infer the input value from the algorithm's outputs. The privacy budget $\epsilon$ is also used to quantify the strength of privacy protection, with smaller values indicating stronger protection.

\subsubsection{Fundamental LDP Mechanisms}\label{sec:Perturbation Mechanisms for Local Differential Privacy}

Here, we introduce the LDP mechanisms for frequency estimation. Since these protocols are the primary targets of most existing poisoning attacks, understanding their inner workings is essential for analyzing the vulnerabilities discussed later.

\textbf{kRR.} The kRR protocol for frequency estimation was proposed in~\cite{duchi2013local}. The aggregator aims to estimate the frequency $\hat{f}[k]~\forall k \in \Omega$ for domain $\Omega=\{1,2,...,d\}$. Assuming a user possesses item $v\in\Omega$, kRR perturbs $v$ into $y$ using the following equation: 
\begin{align}
    \Pr\left[y=v^\prime\right]=
    \left\{
    \begin{matrix}
      p=\frac{e^\epsilon}{e^\epsilon+d-1},&\text{if}~~v^\prime=v\\
      q=\frac{1}{e^\epsilon+d-1},&\text{if}~~v^\prime\neq v
    \end{matrix}\right..
\end{align}
Specifically, kRR maintains $v$ unchanged with probability $p$, and perturbs $v$ to any other element in $\Omega$ with probability $q$. The perturbed data $y$ is then sent by the users to the aggregator. 
After receiving the perturbed data $[y_1,y_2,...,y_n]$ from $n$ users, The aggregator calculates the estimated frequency $\hat{f}[k]$ for each item $k \in \Omega$ using the following equation, which provides an unbiased estimate of the genuine frequency $f[k]$: 
\begin{align}\label{f hat}
    \hat{f}\left[k\right]=\frac{\frac{1}{n}\sum_{j=1}^{n}\mathbb{I}_{S\left(y_{j}\right)}^{(k)}-q}{p-q}, 
\end{align}
where $S\left(y_j\right)=\{y_j\}$ is the support set of item $y_j$, and $\mathbb{I}_{S\left(y_{j}\right)}^{\left(k\right)}$ is the indicator function that outputs 1 if $k\in S\left(y_{j}\right)$ and 0 otherwise.

\textbf{OUE.} Optimized Unary Encoding (OUE) and Optimized Local Hashing (OLH)~\cite{Wang2017LocallyDPFE} are also applicable to frequency estimation. Specifically, OUE first encodes a user's input $v \in \Omega$ into a binary vector $e_v$ of length $d$, where the $v$-th bit is 1 and all other bits are 0. Subsequently, OUE independently perturbs each bit of the encoded binary vector. For each bit, if it is 1, it remains 1 with probability $p$. If the bit is 0, it is flipped to 1 with probability $q$. This is formally defined as
\begin{align}
    \Pr\left[y[i]=1\right]=
    \left\{
    \begin{matrix}
      p=\frac{1}{2},&\text{if}~~i=v \\
      q=\frac{1}{e^\epsilon+1},&\text{if}~~i\neq v
    \end{matrix}\right.,
\end{align}
where $y[i]$ is the $i$-th bit of the perturbed binary vector $y$. Then the vector $y$ will be sent to the aggregator. OUE also uses Eq.~\ref{f hat} to estimate frequency with $S\left(y\right)=\{v \mid v\in\Omega \text{ and } y[v]=1\}$.

\textbf{OLH.} Unlike OUE, OLH maps the input $v \in \Omega$ to a hash value $H(v)$ within a smaller domain $\Omega' = \{1, \dots, d'\}$ using a randomly selected hash function $H \in \mathbf{H}$. For optimal performance, the domain size is typically set to $d' = \lceil e^\epsilon + 1 \rceil$.
Then, OLH perturbs the hash value $h$ without altering the hash function $H$. Specifically, hash value $h$ remains unchanged with probability $p'$, and switches to another value in $\Omega'$ with probability $q'$. The perturbation is formally defined as
\begin{align}
    \Pr\left[y=\left(H,a\right)\right]=
     \left\{
     \begin{matrix}
      p'=\frac{e^\epsilon}{e^\epsilon+d'-1}, &\text{if}~~a=H\left(v\right)\\
       q'=\frac{1}{e^\epsilon+d'-1},&\text{otherwise}
     \end{matrix}\right.,
 \end{align}
where $a$ is the perturbed hash value. Then the perturbed hash value is sent to the aggregator along with the hash function. For OLH, the overall probability parameters $p$ and $q$ are $p=q'$ and $q=\frac{1}{d'}\cdot p'+(1-\frac{1}{d'})\cdot q'=\frac{1}{d'}$. Same as kRR and OUE, OLH also uses Eq.~\ref{f hat} to estimate frequency, defining $S\left(y\right)=\{v \mid v\in\Omega\text{ and } H\left(v\right)=h\}$.

\subsubsection{Properties of LDP}

Local differential privacy \textcolor{black}{possesses} three properties: sequential composition property, parallel composition property, and post-processing property. These properties are formally defined as follows:

\begin{property}[sequential composition property~\cite{McSherry2009PrivacyIQ}]
    Given a user dataset $D$ and $n$ privacy algorithms $\{A_1,...,A_n\}$, where each $A_i~(1\leq i\leq n)$ satisfies $\epsilon_i$-LDP, then the sequential composition of $\{A_1,...,A_n\}$ on $D$ satisfies $\sum_{i=1}^n\epsilon_i$-LDP.
\end{property}

\begin{property}[parallel composition property~\cite{McSherry2009PrivacyIQ}]
    Given a user dataset $D$ partitioned into $n$ mutually disjoint subsets $\{D_1,...,D_n\}$, i.e., $D=\bigcup_{i=1}^n D_i$, let $A$ be any privacy algorithm satisfying $\epsilon$-LDP. Then algorithm $A$ satisfies $\epsilon$-LDP when applied to $\{D_1,...,D_n\}$.
\end{property}

\begin{property}[post-processing property~\cite{wang2020locally}]
    %Given a user dataset $D$ and a $\epsilon$-LDP algorithm $A$, releasing $g(A(D))$ for any $g$ still satisfies $\epsilon$-LDP.
    If algorithm $A_1$ satisfies $\epsilon$-LDP, for any algorithm $A_2$, even may not \textcolor{black}{satisfy} LDP, the composition of $A_1$ and $A_2$, namely, $A_2(A_1(\cdot))$ satisfies $\epsilon$-LDP.
\end{property}

\subsubsection{Overview of LDP Applications}\label{sec:Overview of LDP Applications}

LDP has demonstrated its significant application value in various simple data analysis tasks, including frequency estimation~\cite{duchi2013local,arcolezi2021random,Erlingsson2014RAPPORRA,kairouz2016extremal,Wang2017LocallyDPFE}, key-value analysis~\cite{ye2019privkv,gu2020pckv}, mean and variance estimation~\cite{Wang2019CollectingAA}, numerical distribution estimation~\cite{li2020estimating,cheu2021manipulation}, and frequent item mining~\cite{li2022frequent,Qin2016HeavyHE,wang2018locally,wang2018privset,du2024top}. Beyond these, LDP's versatility has extended to complex scenarios such as real-time data streams, range queries, and structured data like graphs and trajectories, ensuring robust privacy across diverse data relationships.

\textbf{LDP for Streaming Data Processing.} Research in this domain generally focuses on three privacy paradigms: event-level, user-level, and $w$-event-level. For event-level protection, Joseph \emph{et al}.~\cite{joseph2018local} proposed THRESH, which manages budget consumption via a global update voting mechanism, though its fixed frequency limits infinite stream applications. Wang \emph{et al}.~\cite{wang2020continuous} adapted threshold truncation to balance privacy and accuracy in numerical streams, while Li \emph{et al}.~\cite{li2024local} developed a heavy hitter detection mechanism optimized for limited memory. In user-level protection, Bao \emph{et al}.~\cite{baocgm} introduced CGM, injecting time-correlated Gaussian noise, whereas Erlingsson \emph{et al}.~\cite{erlingsson2019amplification} utilized a binary tree-based online statistical algorithm. However, like most user-level methods, these methods struggle with infinite streams. To address $w$-event-level requirements, Wang \emph{et al}.~\cite{wang2020towards} focused on pattern-aware collection. Recently, Ren \emph{et al}.~\cite{LDP_IDS} proposed LDP-IDS for infinite streams, employing Exploration-Exploitation mechanisms and a User Recycling framework to deliver a low-cost, high-utility solution.

\textbf{LDP for Multi-dimensional Range Queries.} Yang \emph{et al}.~\cite{yang2020answering} constructed TDG and HDG algorithms, using one-dimensional grid frequencies and two-dimensional response matrices to answer multi-dimensional range queries. Wang \emph{et al}.~\cite{wang2022prism} innovated by integrating prefix sums with maximum entropy optimization. Cormode \emph{et al}.~\cite{cormode2019answering} analyzed structural trade-offs, demonstrating that wavelet transforms excel under high privacy budgets while tree structures perform better with low budgets. A key research line follows Wang \emph{et al}.'s HIO~\cite{wang2019answering}, which introduced attribute domain tree decomposition. Building on this, Du \emph{et al}.~\cite{du2021ahead} implemented a dynamic frequency threshold to prevent over-segmentation of low-frequency nodes. Wang \emph{et al}.~\cite{wang2023privnud} further refined this by determining decomposition based on weighted noise sums and allowing flexible branching factors. Most recently, Wang \emph{et al}.~\cite{wang2024pripl} proposed PriPL-Tree, which replaces uniform error modeling with piecewise linear functions to improve accuracy.

\textbf{LDP for Graph Structure Analysis.} Qin \emph{et al}.~\cite{qin2017generating} developed LDPGen for synthetic graph generation via incremental clustering, while Zheng \emph{et al}.~\cite{zhang2020differentially} utilized LDP to analyze software control-flow graphs. Sun \emph{et al}.~\cite{sun2019analyzing} proposed LDP subgraph counting algorithms. Ye \emph{et al}.~\cite{ye2020towards,ye2020lf} developed single-round graph metric estimation algorithms with randomized response. Imola \emph{et al}.~\cite{imola2021locally} proposed theoretically unbiased single-round and two-round triangle counting protocols. They later optimized these methods using edge sampling and double clipping~\cite{imola2022communication}. Eden \emph{et al}.~\cite{eden2023triangle} established the theoretical lower error bounds for the single-round framework. Furthermore, Zheng \emph{et al}.~\cite{zheng2022graph} introduced heterogeneous privacy mechanisms for graphs. Liu \emph{et al}.~\cite{liu2024cargo} developed the encryption-assisted triangle counting system. Liu \emph{et al}.~\cite{liu2024edge} designed Edge-RLDP for federated graph analysis.

\textbf{LDP for Trajectory Release.} Existing solutions are broadly classified into point perturbation and synthesis-based methods. Point perturbation methods add noise to spatial points in trajectory data before publication. In this category, NGRAM~\cite{cunningham2021real} employs a three-phase framework. It first decomposes data into spatial-temporal regions, then perturbs overlapping n-grams via the exponential mechanism, and finally reconstructs continuous trajectories through optimization. Similarly, ATP~\cite{zhang2023trajectory} improves perturbation by explicitly integrating directional information. Synthesis-based methods generate synthetic data that mimics real distributions. For instance, LDPTrace~\cite{gursoy2018utility} extracts start/end points, intra-trajectory transitions and length to construct a Markov-based generative model. While LDPTrace is limited to static synthesis, RetraSyn~\cite{hu2024real} advances this by maintaining a dynamic global mobility model, enabling effective on-the-fly trajectory synthesis.

\textcolor{black}{Besides these applications, LDP has demonstrated its potential across broad domains. For geolocation services, advanced LDP mechanisms have been utilized to safeguard users' location privacy during location-based queries and spatial worker recruitment~\cite{wang2022srr,zhang2025maximizing}. In high-dimensional data analytics, LDP facilitates secure marginal release and crowdsourced data publication while effectively maintaining data utility~\cite{zhang2018calm,ren2018textsf}. Furthermore, LDP is highly effective in truth discovery, enabling reliable truth inference over sparse crowdsourcing data, continuous data streams, and mobile crowdsensing applications~\cite{sun2018truth,zhang2022privtdsi,zhang2025locally1,zhang2025locally2}. Recommendation systems also leverage LDP to protect users' sensitive preferences without severely degrading accuracy~\cite{shin2018privacy,neera2021private,zheng2022matrix,zhang2025privacy}. Finally, in federated learning, LDP has been widely integrated to ensure secure private aggregation, optimize perturbation mechanisms, and protect distributed model training across various environments~\cite{sun2021ldp,truex2020ldp,zhao2020local,duan2025analyzing}.}

\section{Problem Formulation}\label{Sec:Problem Formulation}

While LDP provides robust privacy guarantees across various scenarios, its resilience against malicious manipulation has not been fully explored. In the following sections, we shift our focus to the security of LDP protocols, especially in the context of data poisoning. In this section, we establish a unified problem formulation of data poisoning attacks to LDP protocols.

\begin{figure}[htbp]
%\vspace{-1mm}
    \centering
    \includegraphics[width=0.9\linewidth]{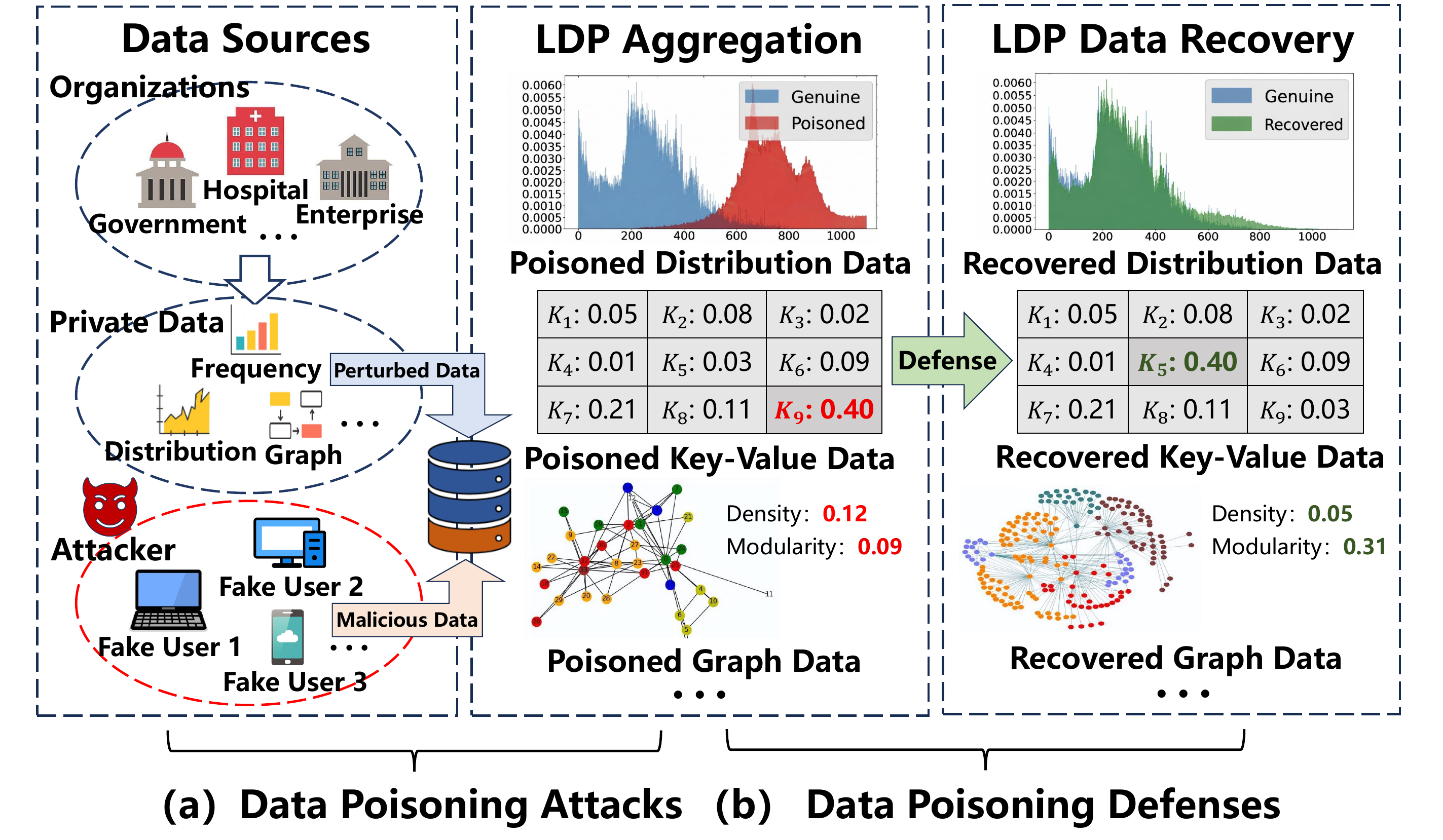}%\vspace{-1.5mm}
    \caption{\textcolor{black}{Data Poisoning Attacks and Defenses to Local Differential Privacy}}
    \label{fig:overview}%\vspace{-1mm}
\end{figure}

\subsection{Basic Assumptions and Attack-Defense Scenarios}

Data poisoning attacks originated in machine learning (ML) security, where an attacker injects malicious samples into training datasets to compromise model integrity or availability. Over the past decade, this threat has evolved from targeting traditional neural networks~\cite{shafahi2018poison} to diverse emerging systems, including federated learning~\cite{fang2020local}, reinforcement learning~\cite{wu2023reward}, and generative models~\cite{shan2024nightshade,aghakhani2024trojanpuzzle}, establishing rigorous paradigms for evaluating algorithmic robustness.

With the maturity of data poisoning research in machine learning, this paradigm has gradually extended to the domain of privacy-preserving computing. Researchers are now exploring the security of LDP protocols through the lens of data poisoning. 
As shown in Figure~\ref{fig:overview}(a), a typical data poisoning attack against LDP assumes that an attacker can inject fake users into the system and leverage these fake users to submit carefully designed malicious data to the aggregator. The LDP protocol requires all users to submit perturbed data. As long as the malicious data stays within the protocol's valid output range, the aggregator cannot determine whether it is a result of privacy-preserving perturbation or a deliberate attempt to bias the results. Consequently, when the aggregator utilizes the received data, including genuine users' data and fake users' malicious data, for estimation, the malicious part will inevitably skew the results, causing the estimates to deviate from the ground truth.

This attack model is highly practical as the injection of fake users can be achieved by either compromising genuine users with malicious code or acquiring user identities through illicit markets~\cite{Cao2021poisonFE,Li2023Finegrained}. 
Empirical evidence from previous studies~\cite{Thomas2013Trafficking} has shown that the attacker can readily acquire compromised accounts on major platforms like X (formerly Twitter), Google, and Hotmail for as little as \$0.004 per account. Furthermore, reports indicate that the prevalence of bot accounts on social platforms averages 20\% during global social events~\cite{ng2025global,FacebookFakeUser}, and can spike to as high as 43\% during critical periods like the US elections. These statistics underscore the feasibility of large-scale data poisoning in real-world LDP deployments.

To mitigate the threat of poisoning attacks, the aggregator can employ specialized defensive mechanisms to restore the accuracy of LDP estimates, as illustrated in Figure~\ref{fig:overview}(b). Since standard LDP protocols do not provide built-in protection against poisoning, these defenses typically extend beyond traditional designs by incorporating mechanisms like anomaly detection. By identifying and filtering out malicious data from fake users, these mechanisms ensure the utility and reliability of the published data even under adversarial conditions.

\subsection{Threat Model}

\subsubsection{Attack Instance}
\label{subsec:attack instance}

To systematically analyze the poisoning attacks, we formalize an attack instance as a unified tuple comprising five key dimensions. Formally, an attack instance $\mathcal{A}$ is defined as
\begin{align}
    \mathcal{A} = \langle \mathcal{G}, \mathcal{C}, \mathcal{K}, \mathcal{M}, \mathcal{R}, \mathcal{S}_{attack} \rangle,
\end{align}
where $\mathcal{G}$ represents the attack goal, $\mathcal{C}$ denotes the manipulation capability, $\mathcal{K}$ indicates the knowledge set possessed by the attacker, $\mathcal{M}$ specifies the target LDP protocol, $\mathcal{R}$ quantifies the available attack resources (i.e., the number of fake users the attacker can control or compromise) and $\mathcal{S}_{attack}$ specifies the attack strategy. In the following sections, we will provide the details of $\mathcal{G}$ (Sec.~\ref{sec:Attack Goals}), $\mathcal{C}$ (Sec.~\ref{sec:Attacker's Manipulation Capabilities}), and $\mathcal{K}$ (Sec.~\ref{sec:Attacker's Knowledge of Users}). Sec.~\ref{sec:Data Poisoning Attacks in LDP Protocols} reviews different attack strategies $\mathcal{S}_{attack}$.

\subsubsection{Attack Goals}\label{sec:Attack Goals}

The attack goal $\mathcal{G}$ can be categorized into three categories: untargeted, targeted, and fine-grained.

\begin{itemize}
    \item \textbf{Untargeted Data Poisoning Attacks.} The attacker aims to maximally disrupt the data aggregation of LDP, causing the estimates to deviate as far as possible from the genuine values. Let $\boldsymbol{\theta}$ denote the genuine statistics and $\hat{\boldsymbol{\theta}}$ be the estimated statistics derived under the attack $\mathcal{A}$. The goal is to maximize a global distance metric $\mathcal{L}(\cdot)$ (e.g., $L_p$-norm):
    \begin{align}
        \max_{\mathcal{A}}~\mathcal{L}(\hat{\boldsymbol{\theta}}, \boldsymbol{\theta}).
    \end{align}    

    \item \textbf{Targeted Data Poisoning Attacks.} Targeted attacks allow the attacker to specify certain target items $\mathcal{T}$ and aim 
    to manipulate the estimates of these target items to deviate from the genuine values. Specifically, the goal of targeted attacks is to find an optimal attack $\mathcal{A}$ such that:
    \begin{align}
        \max_{\mathcal{A}} \sum_{t \in \mathcal{T}} d(\hat{\theta}[t], \theta[t]),
    \end{align}
    where $d(\cdot)$ represents a distance metric (e.g., absolute distance), and $\hat{\theta}[t]$ and $\theta[t]$ denote the estimated and genuine statistics (e.g., frequency) of the target item $t$, respectively.

    \item \textbf{Fine-grained Data Poisoning Attacks.} Unlike the previous categories, fine-grained attacks aim to steer the estimates toward a specific, preset target value $\boldsymbol{\theta}_{target}$. The attacker's goal is to minimize the difference between the final estimate and the desired target:
    \begin{align}
        \min_{\mathcal{A}} \| \hat{\boldsymbol{\theta}} - \boldsymbol{\theta}_{target} \|,
    \end{align}
    where $\| \cdot \|$ denotes a distance metric (e.g., $L_2$-norm) quantifying the proximity between the aggregated results and the attacker's goals.

\end{itemize}

\begin{table*}[htbp]
%\color{blue}
\caption{\textcolor{black}{Summary of Evaluation Metrics for LDP Data Poisoning Attacks and Defenses}}\label{tab:metrics}%\vspace{-2.5mm}
\footnotesize
\begin{center}
\renewcommand{\arraystretch}{1.15} 
\scalebox{0.88}{
\begin{tabular}{>{\raggedright\arraybackslash}m{3.3cm} >{\raggedright\arraybackslash}m{6.8cm} >{\raggedright\arraybackslash}m{8.1cm}}
\hline
\textbf{Statistical Tasks} & \textbf{Metrics for Attack Effectiveness} & \textbf{Metrics for Defense Effectiveness} \\ \hline

\textbf{Frequency Estimation} 
& $L_p$-norm~\cite{cheu2021manipulation}, Frequency Gain~\cite{Cao2021poisonFE}, Mean Squared Error (MSE)~\cite{wang2024ldp}, Success Rate (Target in Top-$k$)~\cite{yan2023towards} 
& \begin{tabular}{@{}p{8.1cm}@{}}
\textit{Utility:} $L_p$-norm~\cite{cheu2021manipulation, zhao2025attack}, Item Gain Ratio (IGR)~\cite{li2025mitigating}, MSE~\cite{sun2024ldprecover, sun2025georecover, li2025mitigating, wang2024ldp, song2023efficient, wang2025gfd, murakami2025augmented}, Frequency Gain~\cite{Cao2021poisonFE, huang2024ldpguard, sun2024ldprecover, sun2025georecover, song2023efficient, wang2025gfd, murakami2025augmented}, Normalized Cumulative Rank (NCR)~\cite{yan2023towards}, Communication Bits~\cite{murakami2025augmented} \\ \hline
\textit{Detection:} Detection Rate~\cite{Cao2021poisonFE}, F1-score~\cite{li2025mitigating, yan2023towards}, F2-score~\cite{shuai2025poisoncatcher}
\end{tabular} \\ \hline

\textbf{Frequent Itemset Mining} 
& Top-$k$ Accuracy~\cite{tong2024data} 
& \textit{Utility:} Top-$k$ Accuracy~\cite{tong2024data} \\ \hline

\textbf{Numerical Distribution} 
& Absolute Shift Gain (ASG), Shift Gain Ratio (SGR)~\cite{li2024robustness} 
& \begin{tabular}{@{}p{8.1cm}@{}}
\textit{Utility:} ASG~\cite{li2024robustness} \\ \hline
\textit{Detection:} Area Under Curve (AUC)~\cite{li2024robustness}
\end{tabular} \\ \hline

\textbf{Truth Discovery} 
& Average Utility Damage (AUD)~\cite{zheng2024data} 
& \begin{tabular}{@{}p{8.1cm}@{}}
\textit{Utility:} AUD~\cite{zheng2024data} \\ \hline
\textit{Detection:} AUC~\cite{zheng2024data}
\end{tabular} \\ \hline

\textbf{Graph Machine Learning} 
& Accuracy~\cite{he2025devil} 
& \textit{Utility:} Accuracy~\cite{he2025devil} \\ \hline

\textbf{Federated Learning} 
& Error Rate~\cite{wang2025evaluating} 
& \textit{Utility:} Error Rate~\cite{wang2025evaluating} \\ \hline

\textbf{Ranking Estimation} 
& Overall Gain based on Rank Drops~\cite{zhan2025poisoning} 
& \textit{Utility:} Overall Gain based on Rank Drops~\cite{zhan2025poisoning} \\ \hline

\textbf{Key-value Statistics} 
& Frequency/Mean Gain, Attack Success Rate (ASR)~\cite{Wu2022poisonKey}, MSE~\cite{yaguchi2025fine} 
& \begin{tabular}{@{}p{8.1cm}@{}}
\textit{Utility:} Frequency/Mean Gain~\cite{Wu2022poisonKey} \\ \hline
\textit{Detection:} False Positive Rate (FPR), False Negative Rate (FNR)~\cite{Wu2022poisonKey}
\end{tabular} \\ \hline

\textbf{Graph Statistics} 
& Graph Metric Gain~\cite{HeHuang-412}, Honest/Malicious Error~\cite{roy2025robust} 
& \textit{Utility:} Graph Metric Gain~\cite{HeHuang-412}, Honest/Malicious Error~\cite{roy2025robust} \\ \hline

\textbf{Mean/Variance Estimation} 
& MSE~\cite{Li2023Finegrained} 
& \begin{tabular}{@{}p{8.1cm}@{}}
\textit{Utility:} Accuracy Gain~\cite{Li2023Finegrained} \\ \hline
\textit{Detection:} F1-score~\cite{Li2026LogLikelihood}
\end{tabular} \\ \hline

\textbf{Streaming Data} 
& MSE, Success Rate~\cite{li2026fine} 
& \textit{Utility:} Accuracy Gain~\cite{li2026fine} \\ 

\hline
\end{tabular}
}
\end{center}%\vspace{-6mm}
\end{table*}

\subsubsection{Attacker's Manipulation Capabilities}\label{sec:Attacker's Manipulation Capabilities}

\begin{figure}[htbp]
%\vspace{-1mm}
    \centering
    \includegraphics[width=0.95\linewidth]{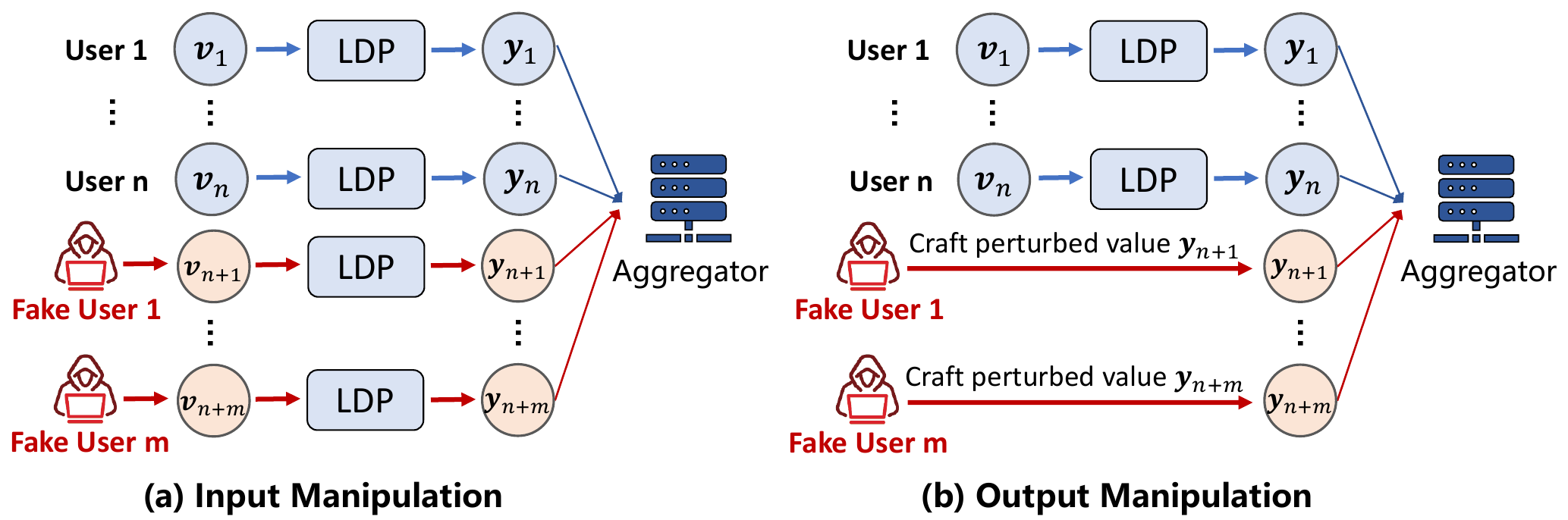}%\vspace{-0.2cm}
    \caption{Input Manipulation vs. Output Manipulation}
    \label{fig:in_output}%\vspace{-2mm}
\end{figure}

The manipulation capability $\mathcal{C}$ is generally divided into two types: input manipulation and output manipulation. 
As shown in Figure~\ref{fig:in_output}, in input manipulation, the attacker treats the LDP protocol as a black box, meaning malicious data must undergo the local perturbation before submission. Conversely, output manipulation treats the LDP protocol as a white box. It assumes the attacker knows the privacy parameters (e.g., $\epsilon$) and the implementation of the LDP protocol, allowing fake users to bypass the local perturbation and submit crafted malicious data directly to the aggregator. 

\textcolor{black}{While bypassing the local perturbation might seem like a strong white-box assumption, it is highly feasible in practice. To prevent direct malicious submissions, real-world systems typically rely on client-side integrity APIs (e.g., Android's SafetyNet) to ensure data originates from unmodified applications. However, empirical studies show that these measures are frequently misimplemented, such as verifying results locally, rendering them trivially bypassable~\cite{ibrahim2021safetynot}. Furthermore, even if the application itself is intact, widespread vulnerabilities in mobile SSL/TLS implementations allow the attacker to easily intercept and manipulate outgoing network traffic~\cite{fahl2012eve}. By exploiting these device-level and network-level vulnerabilities, the attacker can achieve the output manipulation, i.e., directly transmitting unperturbed reports to the aggregator.}

\subsubsection{Attacker's Knowledge of Users}\label{sec:Attacker's Knowledge of Users}

The knowledge set $\mathcal{K}$ reflects the attacker's access to the genuine user dataset $U_{genuine}$. Based on the scope of $\mathcal{K}$, attackers are categorized into full-knowledge, partial-knowledge, and zero-knowledge. Let $\boldsymbol{\theta}$ denote the genuine statistics derived from $D$, and $\tilde{\boldsymbol{\theta}}$ be the attacker's estimation of $\boldsymbol{\theta}$ inferred from $\mathcal{K}$. The three types are defined as follows:

\begin{itemize}
    \item \textbf{Full-knowledge attacker.} This model assumes the attacker possesses all users' LDP inputs, i.e., $\mathcal{K} = U_{genuine} \nonumber$, and can derive the exact ground truth as
    \begin{align}
        \tilde{\boldsymbol{\theta}} &= \boldsymbol{\theta}=\text{Aggregator}(\mathcal{K}),
    \end{align}
    where $\text{Aggregator}(\cdot)$ denotes the statistical aggregation function (e.g., frequency counting or mean estimation). Although this is an extreme assumption, it is relevant in specific scenarios. For example, when two competing aggregators exist, one party that has completed data aggregation may try to prevent the other from conducting data aggregation. Such attacker helps researchers assess maximum threat impact on the LDP system. 
    
    \item \textbf{Partial-knowledge attacker.} In this case, the attacker only knows a subset of user inputs or compromised data, i.e., $\mathcal{K} \subset U_{genuine}$. He wants to use this limited information to estimate the overall distribution of the ground truth. This estimation process can be formulated as
    \begin{align}
        \tilde{\boldsymbol{\theta}} = \Psi(\mathcal{K}) \approx \boldsymbol{\theta},
    \end{align}
    where $\Psi(\cdot)$ represents a statistical inference algorithm used to approximate the global statistics from the partial data. A common variant is Man-in-the-Middle (MITM) attacks, where the attacker intercepts the perturbed LDP reports to infer statistics.
    
    \item \textbf{Zero-knowledge attacker.} This type of attacker operates without any prior information regarding other users' data, implying $\mathcal{K} = \emptyset$. The attack is executed blindly, relying solely on the known vulnerabilities of the LDP protocols.
\end{itemize}

\subsubsection{Attack Effectiveness}
\label{subsec:effectiveness}

\textcolor{black}{The effectiveness of an attack, denoted as $\mathcal{E}(\mathcal{A})$, is quantified based on the objective defined by $\mathcal{G}$. To quantify $\mathcal{E}(\mathcal{A})$, existing studies adopt a variety of evaluation metrics tailored to specific data scenarios, as summarized in Table \ref{tab:metrics}.}

\textcolor{black}{While statistical distance metrics, such as $L_p$-norm~\cite{cheu2021manipulation} and Mean Squared Error (MSE)~\cite{wang2024ldp, Li2023Finegrained, yaguchi2025fine, li2026fine}, are commonly shared across different settings to represent the degree of estimation deviation, many tasks require domain-specific metrics. For instance, attacks on frequency estimation often measure the Frequency Gain~\cite{Cao2021poisonFE} or the Success Rate of pushing target items into the top-$k$ list~\cite{yan2023towards}. In numerical distribution estimation, metrics like Absolute Shift Gain (ASG) and Shift Gain Ratio (SGR) are utilized to quantify distribution shifts~\cite{li2024robustness}. Similarly, attacks on complex tasks employ specific metrics, such as Average Utility Damage (AUD) for truth discovery~\cite{zheng2024data}, Error Rate for federated learning~\cite{wang2025evaluating}, Graph Metric Gain for graph statistics~\cite{HeHuang-412}, and Overall Gain based on Ranking Drops for ranking estimation~\cite{zhan2025poisoning}.}

Generally, regardless of the specific metric used, the overall attack effectiveness $\mathcal{E}(\mathcal{A})$ is positively correlated with the following factors:

\begin{itemize}
    \item \textbf{Resource $\mathcal{R}$:} A larger number of fake users allows the attacker to inject more malicious data, directly increasing the deviation or the precision of estimate manipulation.
    \item \textbf{Capability $\mathcal{C}$:} Output manipulation achieves higher effectiveness than input manipulation by bypassing the local perturbation and submitting malicious reports directly.
    \item \textbf{Knowledge $\mathcal{K}$:} Precise information about genuine data generally enables the attacker to optimize malicious reports for maximum impact under the specified goal $\mathcal{G}$.
    \item \textbf{Strategy $\mathcal{S}_{attack}$:} Sophisticated optimization-driven algorithms can achieve significantly higher gains or steering accuracy than random or heuristic-based injection strategies.
\end{itemize}

\subsection{Defense Formulation}

To systematically analyze the countermeasures against data poisoning, we first formalize a defense instance $\mathcal{D}$ as a tuple:
\begin{align}
    \mathcal{D} = \langle \mathcal{A}, \mathcal{S}_{defense} \rangle,
\end{align}
where $\mathcal{A}$ denotes the attack instance that the defense is designed to mitigate, and $\mathcal{S}_{defense}$ represents the specific defense strategy employed to suppress the attack. Sec.~\ref{sec:Defenses against Data Poisoning Attacks} reviews different defense strategies $\mathcal{S}_{defense}$.

Based on this definition, the primary goal of the defense $\mathcal{D}$ is to restore the utility of LDP statistics. 
Formally, let $\hat{\boldsymbol{\theta}}_{rec}$ denote the statistics recovered by the defense mechanism. The goal of the defense is to find an optimal defense $\mathcal{D}$ to minimize the estimation error $\mathcal{E}(\cdot)$ (e.g., MSE) between the recovered estimates and the genuine statistics $\boldsymbol{\theta}$:
\begin{align}
    \min_{\mathcal{D}} \mathcal{E}(\hat{\boldsymbol{\theta}}_{rec}, \boldsymbol{\theta}).
\end{align}

\textcolor{black}{As summarized in Table \ref{tab:metrics}, existing literature typically evaluates defense strategies from two complementary perspectives: \textit{end-to-end utility metrics} and \textit{intermediate detection metrics}. End-to-end utility metrics evaluate the final quality of the published LDP data, employing metrics such as MSE~\cite{sun2024ldprecover, sun2025georecover, wang2024ldp}, Frequency/Mean Gain~\cite{Cao2021poisonFE, Wu2022poisonKey}, Top-$k$ Accuracy~\cite{tong2024data}, and Accuracy Gain~\cite{Li2023Finegrained, li2026fine}. Conversely, intermediate detection metrics assess the algorithm's capability to accurately identify fake users or malicious items without discarding genuine ones. To this end, metrics such as False Positive/Negative Rates (FPR, FNR)~\cite{Wu2022poisonKey}, Area Under Curve (AUC)~\cite{li2024robustness, zheng2024data}, and F-scores (F1, F2)~\cite{li2025mitigating, yan2023towards, shuai2025poisoncatcher, Li2026LogLikelihood} are widely utilized. Besides utility and security, the defense must remain privacy-compliant, ensuring that the mechanism operates exclusively on perturbed data without compromising the LDP guarantees of genuine users.}

\begin{table*}[h]
\caption{Comparison of Poisoning Attacks against LDP Protocols}
\label{tab:attacks}
%\vspace{-2.5mm}
\footnotesize
\begin{center}
\scalebox{0.85}{
\begin{tabular}{cccccl}
\hline
\textbf{Attack} &
\textbf{Statistical Tasks} &
\textbf{Attack Goal} &
\textbf{Manipulation Type} &
\textbf{Knowledge} &
\textbf{Key Features} \\ \hline

Cheu \emph{et al.}~\cite{cheu2021manipulation} &
Frequency Estimation &
Untargeted &
Input \& Output &
Zero &
Manipulation of $L_p$-norm distance between pre/post frequencies \\

AOA~\cite{tong2024data} &
Frequent Itemset Mining &
Untargeted &
Output &
Full/Partial &
Dynamic target selection and resource allocation \\

Li \emph{et al.}~\cite{li2024robustness} &
Numerical Distribution &
Untargeted &
Output &
Zero &
Rightward distribution shift and normalized evaluation metric \\

Zheng \emph{et al.}~\cite{zheng2024data} &
Truth Discovery &
Untargeted &
Output &
Partial &
Bi-level optimization through a Lagrangian method \\

He \emph{et al.}~\cite{he2025devil} &
Graph Machine Learning &
Untargeted &
Output &
Zero &
Deviation of target-node embeddings \\

\textcolor{black}{Wang \emph{et al.}~\cite{wang2025evaluating}} &
\textcolor{black}{Federated Learning} &
\textcolor{black}{Untargeted} &
\textcolor{black}{Input \& Output} &
\textcolor{black}{Zero/Partial} &
\textcolor{black}{Loss inversion and robust-aggregation evasion} \\

RPA~\cite{Cao2021poisonFE} &
Frequency Estimation &
Targeted &
Input &
Zero &
Target-independent random attack \\

RIA~\cite{Cao2021poisonFE} &
Frequency Estimation &
Targeted &
Input &
Zero &
Random target-item selection \\

MGA~\cite{Cao2021poisonFE} &
Frequency Estimation &
Targeted &
Output &
Zero &
Direct submission of optimal malicious data \\

APA~\cite{li2025mitigating} &
Frequency Estimation &
Targeted &
Output &
Zero &
Attack-pattern concealment via strategic bit setting in reports \\

BLAGA~\cite{yan2023towards} &
Frequency Estimation &
Targeted &
Output &
Zero &
Malicious-data generation in specific probability intervals \\

MLA~\cite{wang2024ldp} &
Frequency Estimation &
Targeted &
Output &
Zero &
Utility-loss maximization and histogram-smoothness disruption \\

Shuai \emph{et al.}~\cite{shuai2025poisoncatcher} &
Frequency Estimation &
Targeted &
Input \& Output &
Zero &
Multi-stage poisoning of input, rules, and output in IIoT \\

Zhan \emph{et al.}~\cite{zhan2025poisoning} &
Ranking Estimation &
Targeted &
Input \& Output &
Partial &
Iterative refinement of the optimal attack item (set) \\

Wu \emph{et al.}~\cite{Wu2022poisonKey} &
Key-value Statistics &
Targeted &
Input \& Output &
Zero &
Two-objective attack on key frequency and mean \\

He \emph{et al.}~\cite{HeHuang-412} &
Graph Statistics &
Targeted &
Input \& Output &
Zero &
Target-node centrality and clustering-coefficient deviation \\

Chowdhury \emph{et al.}~\cite{roy2025robust} &
Graph Statistics &
Targeted &
Input \& Output &
Zero &
Degree-estimation manipulation for node-influence ranking bias \\

Li \emph{et al.}~\cite{Li2023Finegrained} &
Mean/Variance Estimation &
Fine-grained &
Input \& Output &
Partial &
Precise manipulation of mean and variance \\

Yaguchi \emph{et al.}~\cite{yaguchi2025fine} &
Key-value Statistics &
Fine-grained &
Output &
Partial &
Matrix-inversion-based optimization of malicious reports \\

Li \emph{et al.}~\cite{li2026fine} &
Streaming Data &
Fine-grained &
Input \& Output &
Partial &
Streaming-estimate manipulation via protocol-logic mimicry \\

\hline
\end{tabular}
}
\end{center}
%\vspace{-6mm}
\end{table*}

\section{Data Poisoning Attacks to LDP Protocols}\label{sec:Data Poisoning Attacks in LDP Protocols}

In this section, we detail LDP data poisoning attacks. We systematically review the attack strategies $\mathcal{S}_{attack}$ that are categorized into untargeted, targeted, and fine-grained types. This taxonomy provides the most intuitive framework for understanding the attacks, as the goal $\mathcal{G}$ fundamentally determines the attacker's behavior and the resulting impact on the system. Within each category, we further organize the discussion across different types of protocols $\mathcal{M}$.
Table~\ref{tab:attacks} compares existing attack methods.

\subsection{Untargeted Data Poisoning Attacks}
Here, we introduce untargeted data poisoning attacks and give corresponding open problems.

\subsubsection{\textbf{Attacks against LDP Frequency Estimation.}} Cheu \emph{et al}.~\cite{cheu2021manipulation} initiated the untargeted data poisoning attacks against LDP protocols for frequency estimation. Specifically, they explored how the attacker manipulates the $L_p$ norm distance between pre-attack and post-attack frequencies. Their study shows that, while any algorithm can be manipulated by the attacker who \textcolor{black}{lies} about their inputs, non-interactive LDP protocols can be manipulated to a much greater extent.

\subsubsection{\textbf{Attacks against LDP Frequent Item Mining.}} Tong \emph{et al}.~\cite{tong2024data} introduced the Adaptive Orchestration Attack (AOA), a strategy designed to maximally disrupt the top-$k$ hit rate of LDP frequent item mining. Specifically, the following three steps are executed whenever the mining algorithm invokes the LDP frequency estimation:

\begin{itemize}
    \item \textbf{Attack Resource Estimation.} The attacker first quantifies the number of fake users participating in this attack iteration to estimate the total available attack resources.
    \item \textbf{Item Set Refinement.} Based on the available resources, the attacker identifies $L$ non-top-$k$ items with the goal of elevating them into the top-$k$ through the next step.
    \item \textbf{Poisoned Data Generation.} This step adaptively allocates attack resources across the $L$ selected items. Specifically, items with lower pre-attack frequencies receive more resources to inflate their frequencies, thereby ensuring that the $L$ selected items can successfully displace legitimate items in the top-$k$ ranking.
\end{itemize}

Implementing AOA requires the knowledge of genuine user data distribution. The authors considered both full-knowledge attacker and partial-knowledge attacker. Experiments revealed that a partial-knowledge attacker can achieve attack effectiveness comparable to that of a full-knowledge attack even with access to only 10\% of the user data.

\subsubsection{\textbf{Attacks against Numerical Distribution Estimation.}} Li \emph{et al.}~\cite{li2024robustness} proposed data poisoning attacks to shift the estimated frequency distribution rightward as much as possible. To quantify attack effectiveness, they developed a novel attack effectiveness evaluation metric based on baseline attacks. 
Assume the user distribution is discretized into $m_o$ disjoint intervals. 
They first proposed Absolute Shift Gain (ASG) based on Wasserstein distance:
\begin{align}
    \text{ASG}(X,\hat{X}_a)=\sum_{u=1}^{m_o}(P(X,u)-P(\hat{X}_a,u)),
\end{align}
where $X$ and $\hat{X}_a$ are the $m_o$-dimensional frequency vectors of the genuine and post-attack distributions, respectively, and $P(\cdot, u)$ denotes the corresponding cumulative distribution function (CDF) up to the $u$-th interval. A larger ASG indicates better attack effectiveness. A negative ASG means leftward shift. ASG is simple but still influenced by fake user count and genuine distribution. It fails to clearly show advantages of optimized attacks over baselines. Thus, they also proposed Shift Gain Ratio (SGR), normalized by baseline attacks:
\begin{align}
    \text{SGR}(\hat{X}_a)=\frac{\text{ASG}(X,\hat{X}_a)}{\text{ASG}(X,X_a^{base})}
\end{align}
where $X_a^{base}$ denotes distribution manipulated by baseline attacks like input manipulation. 

For attack implementation, the authors heuristically transformed the right-shift goal into maximizing the frequency of the rightmost interval. Consequently, fake users are instructed to submit malicious reports that directly support the rightmost interval to the aggregator.

\subsubsection{\textbf{Attacks against LDP Truth Discovery.}} Zheng \emph{et al.}~\cite{zheng2024data} constructed an output manipulation framework for LDP truth discovery systems. Specifically, they formulated the data poisoning attack as a bi-level optimization problem, where the upper-level objective is to maximize the deviation of inferred truths from ground truth, and the lower-level constraint involves the LDP-based truth discovery process. By solving this NP-hard problem through an augmented Lagrangian method, the attacker can effectively overturn the aggregated results and gain maximum attack profits against weight-based truth discovery methods.

\subsubsection{\textbf{Attacks against LDP Graph Machine Learning.}} He \emph{et al.}~\cite{he2025devil} proposed data poisoning attacks targeting LDP graph machine learning systems. Their approach involves injecting multiple fake nodes into the graph and establishing malicious links with genuine target nodes to exploit the message-passing mechanism of Graph Neural Networks (GNNs). By selecting extreme feature values within the legal LDP perturbation range, the attack effectively distorts the aggregated embeddings on the server side, significantly degrading the utility of downstream tasks like node classification and link prediction.

\subsubsection{\textbf{Attacks against LDP Federated Learning.}} 
\textcolor{black}{Wang \emph{et al.}~\cite{wang2025evaluating} investigated attacks against LDP-enabled federated learning protocols. Driven by the goal of maximizing the global training loss, they proposed a comprehensive attack framework consisting of two primary strategies, Local Loss Reversal Attack (LLRA) and Targeted Model Manipulation Attack (TMMA). LLRA operates under a zero-knowledge scenario, relying solely on the compromised client's own local data and model parameters to compute inverted gradients. TMMA assumes a partial-knowledge scenario where the attacker knows the total number of users and the number of compromised ones. This allows the attacker to estimate benign updates and solve for optimal malicious reports. To counter Byzantine-resilient protocols (e.g., Multi-Krum~\cite{blanchard2017machine} and trimmed mean~\cite{yin2018byzantine}), the authors developed an adaptive poisoning attack that formulates the robust aggregation rules as constraints during adversarial training, enabling the malicious reports to evade detection while halting model convergence.}

\subsubsection{\textbf{Open Problems: Untargeted Attacks.}}

$\bullet$ \textit{\textbf{Stealthiness of Untargeted Attacks.}} The goal of untargeted attacks is to maximally deviate the LDP estimates from the genuine values, without considering the rationality of the estimates after the attack. This makes the untargeted attacks easy to be detected. 
For example, in LDP frequent item mining, the attacker aims to promote as many non-top-$k$ items to top-$k$ as possible. However, the aggregator may obtain the predicted results of the top-$k$ item mining from some source (e.g., from the last published data). If the LDP estimation results differ greatly from the predicted results, the aggregator may suspect the existence of a data poisoning attack.
How to undermine the performance of LDP protocols as much as possible while ensuring stealthiness remains an open problem.

$\bullet$ \textit{\textbf{Dependency on Auxiliary Knowledge and Black-box Attacks.}} 
Most existing untargeted poisoning strategies rely heavily on the assumption that the attacker possesses comprehensive knowledge of the LDP system, including the specific perturbation mechanism (e.g., OUE vs. OLH), the privacy budget $\epsilon$, and even the underlying distribution of genuine users' data~\cite{tong2024data}. For instance, optimization-based attacks~\cite{zheng2024data} often require precise gradients derived from the aggregator's known loss function. However, in realistic deployment scenarios, the aggregator may hide system parameters or employ randomized aggregation protocols, forcing the attacker to operate in a black-box setting. An open challenge is to design protocol-agnostic untargeted attacks that can robustly degrade the utility of a wide range of LDP mechanisms without accessing internal system configurations or requiring prior knowledge of the legitimate data distribution.

\subsection{Targeted Data Poisoning Attacks}
Here, we introduce targeted data poisoning attacks, present the common property of untargeted and targeted attacks, and give open problems of targeted data poisoning attacks.

\subsubsection{\textbf{Attacks against LDP Frequency Estimation.}} 
Cao \emph{et al}.~\cite{Cao2021poisonFE} conducted the first study of targeted poisoning attacks against LDP frequency estimation. They proposed three distinct attack methods—Random Perturbed-value Attack (RPA), Random Item Attack (RIA), and Maximal Gain Attack (MGA). The goal of these attacks is to maximize the frequencies of items in a target set $T \subseteq \Omega$:
\begin{align}
    \max \sum_{t\in T}\mathbb{E}[\hat{f}_a[t]-\hat{f}_b[t]],
\end{align}
where $\hat{f}_b$ and $\hat{f}_a$ denote the estimated frequencies before and after the attack, respectively. $\Omega$ is the entire item domain.

Among the proposed methods, RPA and RIA follow the input manipulation paradigm. Specifically, RPA blindly submits perturbed values of randomly selected items, while RIA requires each fake user to randomly choose an item from the target set $T$ as input. In contrast, MGA utilizes output manipulation to achieve significantly higher effectiveness. By bypassing the LDP perturbation phase, MGA allows the fake users to directly submit crafted malicious data that maximize the expected frequency gain for the target items. The optimal MGA strategy is tailored to the specific LDP protocol:
\begin{itemize}
    \item \textbf{kRR:} Each fake user simply reports an item $y \in T$ to the aggregator.
    \item \textbf{OUE:} In OUE, each \textcolor{black}{fake user} sends a binary vector to the aggregator. Thus, the fake user can maximize the frequencies of multiple target items simultaneously by setting all bits corresponding to target items in the report vector to 1. To maintain stealthiness and avoid detection due to identical reports, they also randomly flip a specific number of non-target bits to 1, ensuring the malicious reports statistically resemble genuine OUE noise.
    \item \textbf{OLH:} The ideal attack requires a hash function $H$ and value $a$ such that $H$ maps all target items to $a$ (i.e., $H(t)=a, \forall t \in T$). Since such a hash function is rare, the attacker typically samples a pool of hash functions and select the one that maximizes the number of target items colliding into the same hash value $a$, and then submits the pair $(H, a)$.
\end{itemize}

Experimental evaluations demonstrated that RIA outperforms RPA by over 10 times, whereas MGA further improves attack effectiveness by approximately 100 times compared to RIA. Moreover, Li \emph{et al.}~\cite{li2025mitigating} improved MGA to Adaptive Pattern Attack (APA), where the attacker can further hide attack patterns by strategically setting bits in the crafted report.

Yan \emph{et al}.~\cite{yan2023towards} generalized Cao \emph{et al}.'s attack for Unary Encoding (UE) protocols in LDP frequency estimation, proposing the Byzantine LDP Amplified Gain Attack (BLAGA). Let $p_{y_j}^{t}$ be the probability that fake user $j$ sets the $t$-th bit of his binary report $y_j$ to 1. For input manipulation like RIA, $p_{y_j}^{t}\in[q,p]$. For output manipulation like MGA, $p_{y_j}^{t}\in[q,1]$. Since both manipulation types share the $p_{y_j}^{t}\in[q,p]$ interval, the attacker should investigate why output manipulation enables $p_{y_j}^{t}$ to reach $[p,1]$. Yan \emph{et al}. designed BLAGA to manipulate fake users' vectors satisfying $p_{y_j}^{t}\in[p,1]$ and demonstrated that intrinsic randomness in LDP protocols amplifies poisoning attacks, enabling output manipulation to access distinct $p_{y_j}^{t}$ ranges unavailable to input manipulation.

Additionally, Wang \emph{et al}.~\cite{wang2024ldp} modeled fake users as Byzantine users. They proposed the Maximal Loss Attack (MLA), which reaches the upper bound of utility loss for specific target items. They also discovered that high-damage attacks like MLA often disrupt the original smoothness of histograms. Zhan \emph{et al}.~\cite{zhan2025poisoning} introduced the concepts of attack cost and optimal attack item (set), and proposed attacks against kRR, OUE and OLH. The goal of these attacks is to lower the rankings of target items selected by the attacker, thereby undermining the accuracy of the ranking estimation under LDP. Shuai \emph{et al.}~\cite{shuai2025poisoncatcher} further adapted attacks proposed in~\cite{Cao2021poisonFE} and applied them to Industrial Internet of Things (IIoT).

\subsubsection{\textbf{Attacks against LDP Protocols for Key-value Data.}} Wu \emph{et al}.~\cite{Wu2022poisonKey} investigated poisoning attacks on key-value data collection, aiming to simultaneously maximize the estimated frequency and mean value of target keys in $\mathbb{T}=\{t_1,t_2,...,t_r\}$. Let $\tilde{f}$ and $\tilde{m}$ denote the frequency and mean estimates, respectively. The attacker's bi-objective optimization problem is formulated as
\begin{align}
    \max \left[
        \begin{matrix}
            \sum_{t\in\mathbb{T}}\mathbb{E}(\tilde{f}_a[t]-\tilde{f}_b[t])\\
            \sum_{t\in\mathbb{T}}\mathbb{E}(\tilde{m}_a[t]-\tilde{m}_b[t])
        \end{matrix}
    \right],
\end{align}
where subscripts $a$ and $b$ indicate post-attack and pre-attack states. This optimization is also achieved through two strategies, input and output manipulations. In input manipulation, fake users generate key-value pairs $\langle t, v_{max}\rangle$ (where $v_{max}$ is the maximum allowable value) for random targets $t \in \mathbb{T}$ and submit the perturbed results to the aggregator. In output manipulation, fake users bypass the perturbation and submit deterministic reports that explicitly associate target keys with the maximum numerical value to the aggregator, thereby ensuring the highest contribution to the aggregated statistics.

\subsubsection{\textbf{Attacks against LDP Protocols for Graphs.}} He \emph{et al}.~\cite{HeHuang-412} proposed a data poisoning attack model targeting graph node degree centrality and clustering coefficient. Specifically, let $\bar{f}_{t,b}$ and $\bar{f}_{t,a}$ be the statistical metric (degree centrality or clustering coefficient) of node $t$ before and after the attack. The attacker aims to maximize the distance between pre-attack and post-attack metrics for target nodes $\textsf{T}=\{t_1,t_2,...,t_r\}$:
\begin{align}
    \max \sum_{t\in\textsf{T}}|\bar{f}_{t,a}-\bar{f}_{t,b}|.
\end{align}
For input manipulation, each fake user randomly selects a target node to establish a connection, perturbs all connections, including this new edge, following LDP protocols, and reports them. This approach indirectly affects graph metrics by increasing target nodes' connection counts. For output manipulation, the attacker employs different strategies for degree centrality and clustering coefficient:  
\begin{itemize}
    \item For degree centrality, each fake user connects to as many target nodes as possible, a strategy theoretically proven to maximize degree gain.
    \item For clustering coefficient, the attacker carefully designs connection patterns between fake and target nodes to form new triangles and utilize correction functions to maximize the clustering coefficient deviation.
\end{itemize}

Chowdhury \emph{et al.}~\cite{roy2025robust} investigated poisoning attacks targeting node degree estimation in LDP-protected graphs. The primary goal of the attacker is to manipulate the perceived influence of specific nodes by instructing fake users to strategically fabricate or suppress edges. This includes degree inflation attacks aimed at promoting fake users as influencers and degree deflation attacks designed to marginalize genuine users. By distorting the global degree vector, the attacker can compromise critical graph-based tasks such as ranking and community detection.

\subsubsection{\textbf{The property: Security-Privacy Trade-off.}}

\textcolor{black}{In both untargeted and targeted data poisoning attacks, existing studies observed the Security-Privacy Trade-off, where a smaller privacy budget $\epsilon$ (i.e., stronger privacy protection) leads to better attack effectiveness~\cite{cheu2021manipulation,Cao2021poisonFE}. In these attacks, the attacker aims to maximally deviate the LDP estimates from genuine values. To achieve the maximum impact, the attacker typically utilizes output manipulation (e.g., MGA~\cite{Cao2021poisonFE}), allowing fake users to bypass the local perturbation phase and directly submit the crafted reports. Since these malicious reports do not undergo the LDP noise addition process, they are completely independent of the privacy budget $\epsilon$. In contrast, when $\epsilon$ is small, genuine users must add a large amount of noise, which diminishes their relative impact on the final estimates. Consequently, the unperturbed malicious data contributes disproportionately more to the target items, yielding a larger attack gain.}

\subsubsection{\textbf{Open Problems: Targeted Attacks.}}

$\bullet$ \textit{\textbf{Attack that Breaks the Security-Privacy Trade-off.}} Existing targeted (and untargeted) attacks satisfy Security-Privacy Trade-off, i.e., the attack effectiveness diminishes with the privacy budget increasing. Thus, the aggregator can deteriorate the effectiveness of targeted (and untargeted) attacks by simply setting a larger privacy budget. How to design a targeted (or untargeted) attack that still maintains good effectiveness even as the privacy budget increases, or one whose effectiveness is completely independent of the privacy budget, remains a critical open problem.

$\bullet$ \textit{\textbf{Relationship between Untargeted and Targeted Attacks.}} Untargeted and targeted attacks are similar to each other. They share the same property-Security-Privacy Trade-off. Both untargeted and targeted attacks aim to manipulate the LDP estimates away from the genuine values. The only difference is that the untargeted attacks manipulate the overall estimates while the targeted attacks focus on specific target items. Thus, can the targeted attacks be converted to the untargeted attacks by simply setting the whole estimation domain as the target items, or can the untargeted attacks be converted to the targeted attacks by simply launching the attack on specific target items? Figuring out the relationship between untargeted and targeted attacks will help us understand more about data poisoning attacks and assist us in designing more effective attacks.

\subsection{Fine-grained Data Poisoning Attacks}
Here, we introduce the only fine-grained data poisoning attacks, present the property of fine-grained attacks. Finally, we give open problems of fine-grained data poisoning attacks.

\subsubsection{\textbf{Attacks against LDP Mean and Variance Estimation.}} Li \emph{et al.}~\cite{Li2023Finegrained} introduced fine-grained attacks to precisely steer mean and variance estimates toward specific targets $\mu_t$ and $\sigma_t^2$. To achieve such goal, the authors proposed Input Poisoning Attack (IPA) and Output Poisoning Attack (OPA), considering input manipulation and output manipulation, respectively. The IPA leverages LDP's unbiasedness to solve a constrained optimization problem, determining pre-perturbation inputs that align the estimates with the targets. Conversely, OPA bypasses perturbation to construct crafted reports that sum up to the target statistics and submits them directly to the aggregator.

\subsubsection{\textbf{Attacks against LDP Protocols for Key-value Data.}} Yaguchi \emph{et al.}~\cite{yaguchi2025fine} investigated fine-grained data poisoning attacks against LDP protocols tailored for key-value data. They modeled the manipulation of aggregated statistics as a system of linear equations, deriving protocol-specific transition matrices that link the distribution of malicious reports to the final estimates. The attacker uses matrix inversion to optimize the ratio of positive, negative, and null reports among fake users, allowing both frequency and mean estimates to be shifted precisely to specific targets. Their findings demonstrate that such attacks are feasible even with a minimal fraction of fake users, further revealing a trade-off where high-utility protocols exhibit greater vulnerability to fine-grained manipulation.

\subsubsection{\textbf{Attacks against Streaming LDP Protocols.}} Li \emph{et al.}~\cite{li2026fine} extended the paradigm of fine-grained data poisoning from static settings to data streams. Unlike one-shot attacks, their goal is to continuously manipulate the estimated stream to match a time-varying target stream. To address the challenge of adaptive aggregation strategies in streaming LDP, they proposed a unified adaptive attack framework comprising three composable modules, Dissimilarity Manipulation Attack (DMA), Manipulation Strategy Determination (MSD), and Publication Manipulation Attack (PMA). Specifically, MSD mimics the aggregator's logic to greedily select the attack strategy that minimizes the manipulation gap. DMA manipulates the estimated dissimilarity to steer the protocol's decision. PMA injects crafted data to bias the final released statistics towards the target.

\subsubsection{\textbf{The Property: Security-Privacy Consistency}}

\textcolor{black}{Recall that untargeted and targeted attacks exhibit a Security-Privacy Trade-off, where stronger privacy (smaller $\epsilon$) enhances attack effectiveness~\cite{cheu2021manipulation,Cao2021poisonFE}. Conversely, Li \emph{et al.}~\cite{Li2023Finegrained} observed Security-Privacy Consistency in fine-grained attacks, where weaker privacy (larger $\epsilon$) yields better fine-grained attack effectiveness.} \textcolor{black}{This divergence stems from how distinct attack goals interact with LDP noise. Untargeted and targeted attacks aim to maximize statistical deviation. When $\epsilon$ is small, heavy noise obscures the genuine data distribution, allowing unperturbed malicious data to easily dominate the aggregation. In contrast, fine-grained attacks aim to precisely steer estimates to a target value rather than maximizing error. Here, the significant variance introduced by heavy LDP noise makes exact target alignment challenging. Therefore, fine-grained attacks benefit from a larger $\epsilon$ (weaker privacy), which reduces noise and ensures the precision of manipulation.}

\textcolor{black}{Together, the Security-Privacy Trade-off and Security-Privacy Consistency map a more holistic threat landscape of LDP under data poisoning. LDP protocols become highly vulnerable to untargeted/targeted attacks under strong privacy protection (small $\epsilon$), while being susceptible to fine-grained attacks under weak privacy protection (large $\epsilon$). This inherently complicates the design of secure LDP protocols and creates a disturbing dilemma for selecting the privacy parameter $\epsilon$.}

\subsubsection{\textbf{Open Problems: Fine-grained Attacks.}}

$\bullet$ \textit{\textbf{The Necessity of Attack Conditions.}} Fine-grained attacks allow the attacker to manipulate the LDP estimates more precisely. However, only when the number of fake users meets specific conditions can such attacks be launched. In real-world scenarios, the attacker cannot guarantee that the number of fake users always meets the attack conditions. If the attacker launches the attack only when the number of fake users meets these conditions, he will miss many opportunities to manipulate the LDP estimates. Thus, it is important to thoroughly assess the necessity of these attack conditions and figure out if there are fine-grained attacks that can be launched without meeting specific attack conditions.

$\bullet$ \textit{\textbf{What the Security-Privacy Consistency Implies.}} Fine-grained attacks satisfy Security-Privacy Consistency, which means a larger privacy budget benefits the attack. Coincidentally, for LDP protocols, a larger privacy budget also benefits the estimation. Many LDP protocols~\cite{LDP_IDS,du2021ahead,wang2023privnud} utilize this to model the estimation error and optimize the estimation performance. Thus, is it possible for fine-grained attacks to model and optimize their attack effectiveness by simply drawing on the methods used in LDP protocols?

\subsection{Open Problems in Data Poisoning Attacks}\label{Sec:Open Problems for Data Poisoning Attacks}

Apart from the open problems for each category of data poisoning attacks, here we present the open problems for general poisoning attacks. 

$\bullet$ \textit{\textbf{Attacks in More Complex Data Scenarios.}} Existing data poisoning attack studies predominantly focus on simple data scenarios like frequency and mean/variance estimation, lacking systematic exploration of attack mechanisms for more complex scenarios in Sec.~\ref{sec:Overview of LDP Applications}. Without corresponding data poisoning attacks, it is impossible to comprehensively measure the security of LDP protocol. However, LDP protocols for complex data usually consist of multiple coupled phases to improve the utility of the published data. How to find the appropriate attack surfaces and design data attacks that can achieve the global optimum is challenging.

$\bullet$ \textit{\textbf{Unification of Untargeted, Targeted and Fine-grained Attacks.}} Existing studies excessively concentrate on optimizing untargeted/targeted attack paradigms, resulting in insufficient theoretical depth for fine-grained-attack model construction and effectiveness quantification. However, a previous study~\cite{Li2023Finegrained} has shown that only by constructing both untargeted/targeted and fine-grained attacks can we obtain a complete LDP security landscape. We envision the establishment of a unified attack framework for untargeted, targeted and fine-grained attacks as a vital step towards a deeper understanding of the security of the LDP protocols.

\section{Defenses against Data Poisoning Attacks}\label{sec:Defenses against Data Poisoning Attacks}

To safeguard LDP protocols against data poisoning attacks $\mathcal{A}$, the research community has developed various defense strategies $\mathcal{S}_{defense}$. Following the attack taxonomy, we categorize existing defenses based on the target goal $\mathcal{G}$ and further analyze their implementation across different types of protocols $\mathcal{M}$.
Table~\ref{tab:defenses} compares existing defense methods.

\begin{table*}[t]
\caption{Comparison of Defense Mechanisms against LDP Poisoning}
\label{tab:defenses}
%\vspace{-2.5mm}
\footnotesize
\begin{center}
\scalebox{0.85}{
\begin{tabular}{cccl}
\hline
\textbf{Defense} &
\textbf{Statistical Tasks} &
\textbf{Defended Attacks} &
\textbf{Key Features} \\ \hline

HST/EST~\cite{cheu2021manipulation} &
Frequency Estimation &
Cheu \emph{et al.}~\cite{cheu2021manipulation} &
Attack-impact limitation via binary signal compression \\

RobustLDP~\cite{zhao2025attack} &
Frequency/Mean Estimation &
Attack-agnostic &
High-budget performance enhancement via grouped signal feedback \\

Tong \emph{et al.}~\cite{tong2024data} &
Frequent Itemset Mining &
AOA~\cite{tong2024data} &
Security of LDP frequency estimation or enhancement of protocol randomness \\

Li \emph{et al.}~\cite{li2024robustness} &
Numerical Distribution &
Li \emph{et al.}~\cite{li2024robustness} &
Zero-shot detection via distribution reconstruction \\

Zheng \emph{et al.}~\cite{zheng2024data} &
Truth Discovery &
Zheng \emph{et al.}~\cite{zheng2024data} &
Malicious-worker identification and removal via differential evolution \\

He \emph{et al.}~\cite{he2025devil} &
Graph Machine Learning &
He \emph{et al.}~\cite{he2025devil} &
Defense via graph-homophily analysis and anomalous-node detection \\

Cao \emph{et al.}~\cite{Cao2021poisonFE} &
Frequency Estimation &
RPA, RIA, MGA~\cite{Cao2021poisonFE} &
Normalization, fake-user detection, and conditional-probability detection \\

LDPGuard~\cite{huang2024ldpguard} &
Frequency Estimation &
RPA, RIA, MGA~\cite{Cao2021poisonFE} &
Dual-round collection and data recovery via adversarial data generation \\

LDPRecover~\cite{sun2024ldprecover} &
Frequency Estimation &
RPA, RIA, MGA~\cite{Cao2021poisonFE} &
Frequency decoupling and genuine-frequency recovery via optimization \\

GeoRecover~\cite{sun2025georecover} &
Frequency Estimation &
MGA~\cite{Cao2021poisonFE} and
Cheu \emph{et al.}~\cite{cheu2021manipulation} &
LDPRecover modification with dual-round collection \\

Li \emph{et al.}~\cite{li2025mitigating} &
Frequency Estimation &
MGA~\cite{Cao2021poisonFE} and APA~\cite{li2025mitigating} &
Fake-user and anomalous-data detection with post-processing recovery \\

Yan \emph{et al.}~\cite{yan2023towards} &
Frequency Estimation &
BLAGA~\cite{yan2023towards} &
Target-item discovery via unsupervised expectation maximization \\

LDP-Purifier~\cite{wang2024ldp} &
Frequency Estimation &
MLA~\cite{wang2024ldp} &
Histogram repair with dynamic threshold calibration \\

Song \emph{et al.}~\cite{song2023efficient} &
Frequency Estimation &
RIA, MGA~\cite{Cao2021poisonFE} &
Verifiable protocols based on an interactive architecture \\

GFD~\cite{wang2025gfd} &
Frequency Estimation &
MGA~\cite{Cao2021poisonFE} &
Estimate recovery via Isolation Forest and Group Filtering \\

PoisonCatcher~\cite{shuai2025poisoncatcher} &
Frequency/Mean Estimation &
Shuai \emph{et al.}~\cite{shuai2025poisoncatcher} &
Temporal, correlation, and pattern anomaly detection in IIoT \\

Fine-filter~\cite{zhou2025fine} &
Frequency Estimation &
RPA, RIA, MGA~\cite{Cao2021poisonFE} &
Fake-user filtering via group-wise statistical pattern comparison \\

Murakami \emph{et al.}~\cite{murakami2025augmented} &
Frequency Estimation &
MGA~\cite{Cao2021poisonFE,murakami2025augmented} &
Noise-generation shift to the shuffler for attack mitigation \\

\textcolor{black}{Defenses~\cite{Cao2021poisonFE,sun2024ldprecover}} &
\textcolor{black}{Ranking Estimation} &
\textcolor{black}{Zhan \emph{et al.}~\cite{zhan2025poisoning}} &
\textcolor{black}{Direct application of existing frequency-based defenses%
~\cite{Cao2021poisonFE,sun2024ldprecover}} \\

Wu \emph{et al.}~\cite{Wu2022poisonKey} &
Key-value Statistics &
Wu \emph{et al.}~\cite{Wu2022poisonKey} &
Fake-user detection based on one-class classifiers or anomaly scores \\

He \emph{et al.}~\cite{HeHuang-412} &
Graph Statistics &
He \emph{et al.}~\cite{HeHuang-412} &
Detection based on frequent itemsets or node-degree differences \\

Chowdhury \emph{et al.}~\cite{roy2025robust} &
Graph Statistics &
Chowdhury \emph{et al.}~\cite{roy2025robust} &
Fake-user detection via consistency checks on redundant edge reports \\

Li \emph{et al.}~\cite{Li2023Finegrained} &
Mean/Variance Estimation &
IPA, OPA~\cite{Li2023Finegrained} &
Sampling-clustering strategy with anomalous-cluster removal \\

Li \emph{et al.}~\cite{Li2026LogLikelihood} &
Frequency and Mean/Variance &
Attacks~\cite{Li2023Finegrained,li2025mitigating,li2024robustness} &
Log-Likelihood Chain framework based on input-output correlation \\

Li \emph{et al.}~\cite{li2026fine} &
Streaming Data &
Li \emph{et al.}~\cite{li2026fine} &
Sampling-based detection and internal consistency checks \\

\hline
\end{tabular}
}
\end{center}
%\vspace{-6mm}
\end{table*}

\subsection{Defenses against Untargeted Attacks}

Here, we introduce the defenses against untargeted data poisoning attacks and give the open problems.

\subsubsection{\textbf{Defenses for LDP Frequency Estimation.}} Cheu \emph{et al.}~\cite{cheu2021manipulation} proposed HST/EST, which limits the impact of untargeted attacks~\cite{cheu2021manipulation} by compressing user information into binary signals, but it suffers from significant performance loss under high privacy budgets.
Zhao \emph{et al.}~\cite{zhao2025attack} addressed this issue by proposing an attack-agnostic defense framework, RobustLDP. It enhances LDP robustness against manipulation attacks by adjusting perturbation domain size through a grouped signal feedback mechanism, significantly optimizing performance under high privacy budgets. RobustLDP for frequency estimation consists of the following three steps:
\begin{itemize}
    \item \textbf{Predefined Grouped Signals.} The aggregator generates grouped signals $\mathbf{s}_i \in [k]^d$ for each user $i$, where $[k]=\{1,2,..,k\}$. It uniformly partitions input domain $\Omega=\{1,2,..,d\}$ into $k$ groups, satisfying $\sum_{l=1}^{d} \mathbf{1}(s_{il}=j) = d/k~\forall j=1,2,...,k$. Here, $s_{il}$ denotes the $l$-th bit of user $i$'s grouped signal $\mathbf{s}_i$, and $\mathbf{1}(\gamma)$ is the indicator function returning 1 if condition $\gamma$ is true, and 0 otherwise.

    \item \textbf{Local Randomization Mechanism.} Users determine their group index $s_{i,v_i}$ based on their inputs $v_i$, then perturb it as follows and report $Y_i$ to the aggregator: 
    \begin{align}
    \Pr(Y_i = j | \mathbf{s}_i, v_i) = 
    \begin{cases} 
    \frac{e^{\epsilon}}{e^{\epsilon} + k - 1} & \text{if } s_{i,v_i} = j \\
    \frac{1}{e^{\epsilon} + k - 1} & \text{otherwise}
    \end{cases}
    \end{align}where $j \in [k]$. This mechanism satisfies $\epsilon$-LDP while compressing the output space to $[k]$.

    \item \textbf{Aggregation Estimator Design.} Due to data poisoning attacks, the aggregator may not receive $Y_i$ from every user. Let $Z_i$ denote the report collected from user $i$. For genuine users, $Z_i=Y_i$; for fake users, $Z_i$ is generated by the attacker. Total number of collected reports is $n$. The aggregator computes frequency estimates $\hat{f}[k]~\forall k\in\Omega$ as
    \begin{align}
    \hat{f}[k] = \frac{1}{c} \left( \frac{1}{n} \sum_{i=1}^{n} \mathbf{1}(Z_i = s_{ik}) - a \right),
    \end{align}where calibration parameters $a = \frac{(d-k)e^{\epsilon} + d(k-1)}{k(d-1)(e^{\epsilon}+k-1)}$ and $c = \frac{d(k-1)(e^{\epsilon}-1)}{k(d-1)(e^{\epsilon}+k-1)}$ ensure unbiased estimation under no-attack conditions.
        
\end{itemize}

\subsubsection{\textbf{Defenses for LDP Frequent Item Mining.}} Tong \emph{et al.}~\cite{tong2024data} explored potential defense strategies against data poisoning attacks in LDP frequent itemset mining protocols, proposing two categories of defenses. The first category, including FilterFO and CryptoFO, aims to protect the LDP frequency estimation protocols adopted by the mining protocols. FilterFO restricts attack impact by discarding user reports where the number of supported items exceeds a threshold. CryptoFO employs cryptographic techniques to verify report legitimacy, preventing the attacker from tampering with perturbed outputs. The second category, including Randk and ReplaceFO, enhances the uncertainty in the mining protocols. Randk randomly expands the size of the itemset to be mined to interfere with the attacker. ReplaceFO weakens attacker manipulation capabilities by dynamically replacing the type of frequency estimation protocol used in the frequent itemset mining protocol.

\subsubsection{\textbf{Defenses for Numerical Distribution Estimation.}} Li \emph{et al}.~\cite{li2024robustness} developed a zero-shot detection method for numerical distribution estimation. \textcolor{black}{Since it can identify poisoning attacks without requiring genuine data or prior knowledge, Li \emph{et al}. also applied it to mean/variance estimation in~\cite{Li2026LogLikelihood}.} The core mechanism relies on a ``reconstruction-perturbation" cycle to capture statistical anomalies. Specifically, the aggregator reconstructs a synthetic dataset $D_1$ from the received perturbed reports $\hat{X}$ and generates a first group of noisy reports by re-applying LDP perturbations. This process is repeated to create a second synthetic dataset $D_2$ and a corresponding second group of reports. The aggregator then establishes a baseline distribution using Wasserstein distances ($W$) between these two synthesized groups. Since malicious reports do not participate in the reconstruction-perturbation cycle, the baseline reflects the expected noise behavior of genuine users. By comparing this baseline with the distance distribution between the actual received data $\hat{X}$ and the synthesized reports via a Kolmogorov-Smirnov (KS) test, the aggregator can detect data poisoning when significant statistical deviations are observed.

\subsubsection{\textbf{Defenses for LDP Truth Discovery.}} For LDP crowdsensing systems, Zheng \emph{et al.}~\cite{zheng2024data} provided a reliable defense for LDP truth discovery algorithms. This defense is formulated as a minimization problem with the goal of identifying and removing corrupted workers who exert the most significant influence on truth deviation. To address the non-differentiable nature of the objective function, the authors utilized a differential evolution (DE) algorithm to find the optimal defense strategy. Experimental results demonstrate that the proposed countermeasure can accurately distinguish malicious behaviors disguised as LDP noise.

\subsubsection{\textbf{Defenses for LDP Graph Machine Learning.}} He \emph{et al.}~\cite{he2025devil} proposed graph homophily analysis and anomaly node detection to defend against untargeted attacks on LDP graph machine learning systems. They systematically evaluated the resilience of LDP graph learning using node-centered and edge-centered homophily metrics, as well as community-based and feature-based anomaly detection techniques like the Girvan-Newman algorithm and $k$-Means clustering. However, their experimental results revealed that these defense strategies exhibit limited effectiveness, as the carefully designed malicious features and links can effectively mimic the statistical properties of legitimate LDP noise.

\subsubsection{\textbf{Open Problems: Defenses against Untargeted Attacks.}}
$\bullet$ \textit{\textbf{Robustness against Adaptive Untargeted Attacks.}} 
Most current defenses operate under the assumption of a static or oblivious attacker who employs fixed strategies for attack. However, this overlooks the threat of adaptive untargeted attacks, where a knowledgeable attacker is aware of the specific defense mechanism in place (e.g., the grouping strategy in RobustLDP~\cite{zhao2025attack} or the reconstruction cycle in Zero-shot detection~\cite{li2024robustness}). Such an attacker could solve an optimization problem to craft malicious reports that technically satisfy the defense's acceptance criteria (e.g., passing the KS test) while still maximizing the disruption to the estimation of the LDP protocols. Developing defense mechanisms that are provably robust against such adaptive attacks—potentially through game-theoretic modeling or randomized defense strategies—remains a critical and largely unexplored research direction.

$\bullet$ \textit{\textbf{Distinguishability Limits in High-privacy Regimes.}} 
The effectiveness of defenses against untargeted attacks heavily relies on the ability to distinguish malicious noise from legitimate privacy-preserving noise. However, in high-privacy regimes (i.e., when the privacy budget $\epsilon$ is very small), the variance of the noise injected by the LDP mechanism becomes dominant, potentially masking the statistical footprint of untargeted poisoning attacks. Existing defenses often degrade in performance or fail completely when $\epsilon$ drops below a certain threshold, as demonstrated in defenses~\cite{cheu2021manipulation,he2025devil}. An urgent open problem is to characterize the distinguishability threshold. Is there a critical value of $\epsilon$ or signal-to-noise ratio below which it is statistically impossible to detect untargeted attacks without violating the privacy of genuine users? Understanding this limit is crucial for setting realistic expectations for defense capabilities in highly sensitive scenarios.

\subsection{Defenses against Targeted Attacks}

Here, we introduce the defenses against targeted attacks under various LDP settings and give the open problems.

\subsubsection{\textbf{Defenses for LDP Frequency Estimation.}} 
\begin{figure}[t]
  \centering
  \includegraphics[width=0.8\linewidth]{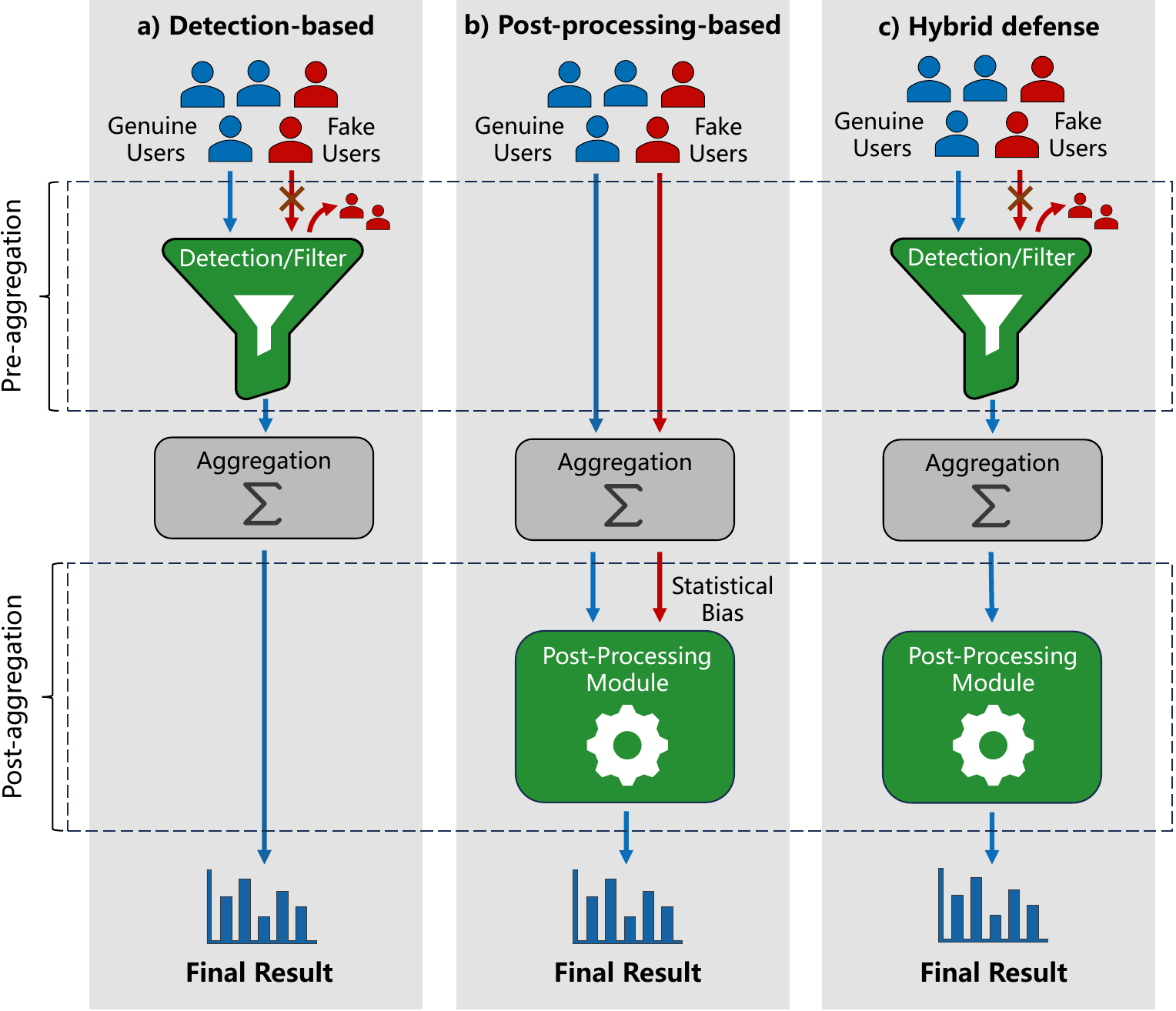}
  \caption{Comparison of Detection-based, Post-processing-based, and Hybrid defenses}
  \label{fig:defense_comparison}
\end{figure}

In response to the severe threat posed by data poisoning attacks, researchers have developed extensive countermeasures to safeguard the integrity of LDP frequency estimation. As illustrated in Figure~\ref{fig:defense_comparison}, these countermeasures can be broadly categorized into three paradigms: detection-based, post-processing-based, and hybrid defenses.

\begin{itemize}
    \item \textbf{Detection-based Defenses.} These approaches aim to identify and isolate fake users (or malicious reports) by analyzing statistical anomalies, reporting patterns, or cross-group deviations. Once identified, these adversarial inputs are filtered out to purify the dataset before the final estimation.
    
    \item \textbf{Post-processing-based Defenses.} These strategies operate on the aggregated results rather than individual inputs. Instead of explicitly labeling and removing specific users, they aim to rectify the distorted frequency distributions by exploiting intrinsic data properties or employing robust statistics to correct the bias introduced by poisoning attacks.

    \item \textbf{Hybrid Defenses.} These strategies \textcolor{black}{hybridize} both detection-based methods and post-processing-based methods for better defense effectiveness.
\end{itemize}

\underline{\textbf{Detection-based Defenses.}} Cao \emph{et al.}~\cite{Cao2021poisonFE} initiated the detection-based defense against their proposed attacks (RIA, MGA and RPA), proposing fake user detection and conditional probability detection. Fake user detection identifies potential fake users by analyzing numerical characteristics of user submissions, eliminating their impact on the final statistics. Conditional probability detection uses probabilistic principles for fake user identification, but it is only applicable to single-target item scenarios. Additionally, fake user detection only works for specific scenarios. These defense methods show limited effectiveness in mitigating data poisoning impacts and cannot fully eliminate the interference of attacks.

To achieve efficient defense against attacks in LDP frequency estimation, Huang \emph{et al}.~\cite{huang2024ldpguard} proposed LDPGuard, a three-stage detection-based framework designed to mitigate various poisoning threats in frequency estimation:

\begin{itemize}
    \item \textbf{Dual-round Data Collection.} The aggregator partitions the privacy budget into two collection rounds ($\epsilon_1, \epsilon_2$). By comparing the frequency estimates from both rounds, the aggregator can identify which attack is adopted (e.g., RIA, MGA, or RPA).
    \item \textbf{Fake-user Ratio Modeling.} LDPGuard exploits the statistical disparity in report consistency between genuine and fake users across two rounds to estimate fake user ratio $\beta=\frac{m}{m+n}$, where $m$ and $n$ are the number of fake and genuine users, respectively. Specifically, the fake user ratio is estimated as $\tilde{\beta}=\frac{(n+m)P_1-CNT}{(n+m)(P_1-P_2)}$, where $P_1$ and $P_2$ are the theoretical probabilities of identical reports for genuine and fake users, respectively, and $CNT$ is the observed count of users with identical reports.
    \item \textbf{Adversarial Data Generation.} Using the estimated ratio $\tilde{\beta}$, the aggregator samples $(n+m)\tilde{\beta}$ malicious records from the identified attack distribution. These sampled adversarial records are then subtracted from the total reports to neutralize the poisoning impact. Finally, the aggregator utilizes the the remaining reports for estimation and publishes the recovered results.
\end{itemize}

Also to defend against Cao \emph{et al.}'s attacks~\cite{Cao2021poisonFE}, Zhou \emph{et al.}~\cite{zhou2025fine} proposed Fine-filter, another detection-based defense. Fine-filter partitions users into clean and mixed groups based on their reported data patterns, locating corrupt items and identifying fake users through cross-group statistical comparisons. Following a similar group-based detection logic, Wang \emph{et al}.~\cite{wang2025gfd} proposed GFD, which first flags suspicious items via the Isolation Forest algorithm~\cite{Liu2008IsolationForest} and then localizes malicious data sources by analyzing the frequency deviations caused by the systematic exclusion of random user groups. 

Furthermore, to defend against attacks in IIoT environments~\cite{shuai2025poisoncatcher}, Shuai \emph{et al}.~\cite{shuai2025poisoncatcher} introduced PoisonCatcher. It integrates temporal similarity, attribute correlation, and pattern stability detectors with a machine learning miner to pinpoint poisoned reports at a fine-grained level, enabling robust defense against sophisticated, time-varying attack patterns.

\underline{\textbf{ Post-processing-based Defenses.}} Beyond fake user detection and conditional probability detection, Cao \emph{et al.}~\cite{Cao2021poisonFE} also proposed Normalization, a post-processing-based defense which recovers the estimated frequencies by simply ensuring that they are non-negative and that their sum is equal to 1.

To pursue a better defense effectiveness against Cao \emph{et al.}'s attacks~\cite{Cao2021poisonFE}, Sun \emph{et al}.~\cite{sun2024ldprecover} proposed LDPRecover, a post-processing framework designed to precisely eliminate malicious biases by mathematically isolating genuine frequency components. The defense mechanism consists of three steps:

\begin{itemize}
    \item \textbf{Frequency Decoupling.} The aggregator decomposes the estimated frequency $\hat{f}[k]$ into a weighted combination of genuine ($\hat{f}_X[k]$) and fake ($\hat{f}_Y[k]$) components. To recover the genuine frequencies, the aggregator computes $\hat{f}_X[k]=(1+\eta)\hat{f}[k]-\eta\hat{f}_Y[k]$, where $\eta=m/n$ represents the ratio of fake to genuine users.
    \item \textbf{Fake Component Estimation:} To isolate the genuine component, the aggregator must first estimate the fake frequency $\hat{f}_Y[k]$. LDPRecover leverages the statistical property that the expected sum of fake frequencies over the domain is a constant: $\mathbb{E} [\sum_{k \in \Omega} \hat{f}_Y[k]] = \frac{1-qd}{p-q}$, where $p$ and $q$ are protocol parameters and $d$ is the domain size. 
    \item \textbf{Optimization Problem Solving.} Using the estimated $\hat{f}_Y[k]$, the aggregator derives the initial recovered genuine frequency through $\hat{f}_X[k] = (1+\eta)\hat{f}[k] - \eta\hat{f}_Y[k]$. Since the recovered $\hat{f}_X[k]$ may contain negative values or not sum to 1, a constrained optimization problem is solved to obtain the final published frequency $\tilde{f}_X[k]$:
    \begin{align}
        \min \textstyle\sum_{k=1}^d (\tilde{f}_X[k]-\hat{f}_X[k])^2,  \space\text{s.t.} \tilde{f}_X[k] \geq 0, \textstyle\sum \tilde{f}_X[k]=1.
    \end{align}
    This ensures that the final result satisfies the fundamental properties of a valid probability distribution.
\end{itemize}

In subsequent work on LDPRecover, Sun \emph{et al.}~\cite{sun2025georecover} modified the framework to make it applicable for data recovery in LDP spatial density estimation, i.e., frequency estimation for geographical locations. They refer to this defense mechanism as GeoRecover. \textcolor{black}{GeoRecover also adopted dual-round data collection used in LDPGuard~\cite{huang2024ldpguard} to estimate the proportion of fake users.}

While LDPRecover and GeoRecover focus on global frequency decoupling, Yan \emph{et al}.~\cite{yan2023towards}'s post-processing strategy targets the identification of specific malicious items. Specifically, to defend against BLAGA~\cite{yan2023towards}, they proposed a data-driven framework that automatically identifies and excludes malicious target items from top-$k$ lists. By utilizing unsupervised expectation maximization (EM) to model the statistical divergence between target and non-target distributions, this method effectively purifies the mining results.

Beyond the exclusion of specific items, other approaches focus on repairing the overall shape of the frequency distribution. Specifically, to defend against MLA~\cite{wang2024ldp}, Wang \emph{et al}.~\cite{wang2024ldp} introduced LDP-Purifier, which restores the structural integrity of aggregated histograms. It identifies maliciously tampered intervals by detecting anomalies in histogram smoothness and calibrates them using uncontaminated genuine bins. A key innovation is its dynamic threshold mechanism, which ensures robust recovery across various perturbation strengths.

\underline{\textbf{Hybrid Defenses.}} 
To counter MGA~\cite{Cao2021poisonFE} and APA~\cite{li2025mitigating}, Li \emph{et al}.~\cite{li2025mitigating} proposed a more advanced hybrid framework integrating fake user detection, anomaly data detection, and post-processing data recovery. The system follows a sequential workflow: user reports first undergo fake user detection for direct elimination; if the attack is sufficiently stealthy to evade individual identification, the aggregator activates an anomaly detection module to scrutinize global statistical shifts. In either scenario, post-processing data recovery is employed to rectify the contaminated results. The detection and post-processing mechanisms are designed as follows:

\begin{itemize}
    \item \textbf{Fake User Detection.} This stage identifies fake users by quantifying the squared error between observed and expected LDP report frequencies, followed by a chi-square test to refine the candidate set of fake users.
     \item \textbf{Anomaly Data Detection:} To capture stealthy poisoning, this module monitors aggregate anomalies and flags cases where the sum of all estimated counts exceeds the total user population $n$. To handle random fluctuations, it utilizes z-score-based confidence intervals to reliably distinguish malicious frequency inflation from inherent LDP noise.
    \item \textbf{Post-processing Data Recovery.} Once an attack is flagged, the aggregator reconstructs the distribution by partitioning items into high-frequency ($\mathcal{H}$) and low-frequency ($\mathcal{L}$) regions, applying a compensation factor to $\mathcal{L}$ to rebalance the global sum. Finally, multiplicative normalization is adopted to ensure the utility of the recovered estimates.
\end{itemize}

Beyond the detection-based and post-processing-based defenses, Song \emph{et al.}~\cite{song2023efficient} proposed verifiable LDP frequency protocols based on an interactive architecture to counter output manipulation. Murakami \emph{et al.}~\cite{murakami2025augmented} introduced an augmented shuffle model that employs local-noise-free protocols, shifting the noise addition process from users to the shuffler through random sampling and dummy data addition to effectively neutralize MGA.

\subsubsection{\textbf{Defenses for LDP Ranking Estimation.}} 
\textcolor{black}{To defend against targeted ranking attacks, existing study~\cite{zhan2025poisoning} has evaluated the direct application of frequency-based defenses, such as Normalization, Fake User Detection~\cite{Cao2021poisonFE}, and LDPRecover~\cite{sun2024ldprecover}. However, experiments revealed that these strategies exhibit insufficient defense effectiveness in ranking attack scenarios. This inadequacy primarily stems from inaccurate recovery and the inherent limitations of frequency-based defenses. Specifically, the attack iteratively selects optimal target items with high support, while some non-target items may not be selected by fake users at all. This creates a significant discrepancy with the defense assumptions. Moreover, without any knowledge of the attack details, the target and non-target item sets identified by the server, as well as their sizes, are inaccurate, leading to flawed recovery. Consequently, while frequency recovery mechanisms might narrow the absolute frequency gap between target and non-target items, they fail to restore their correct relative rankings. This highlights an urgent need for specialized defense mechanisms tailored specifically to ranking estimation.}

\subsubsection{\textbf{Defenses for LDP Protocols for Key-value Data.}} Wu \emph{et al.}~\cite{Wu2022poisonKey} proposed two categories of defense methods against data poisoning attacks in key-value data statistics protocols. The first is one-class classifier-based detection. Messages sent by users during multiple communication rounds are concatenated into feature vectors. These vectors are then fed into the isolation forest algorithm to build anomaly detection models. The aggregator uses known genuine users as a baseline, designates the group containing more known genuine users as the \textit{genuine user group}, and marks the other as the \textit{fake user group}. Users in the fake user group are directly eliminated and excluded from data aggregation. The second is anomaly scores-based detection, which leverages behavioral consistency across multiple collection rounds to identify fake users. The anomaly score is defined as the maximum number of times a user repeatedly sends the same key in historical rounds. In each round of data collection, the detection mechanism calculates the anomaly score for each user. If the score exceeds a preset threshold, the user is determined to be fake.

\subsubsection{\textbf{Defenses for LDP Protocols for Graphs.}} To counter the threats identified in their work, He \emph{et al}.~\cite{HeHuang-412} developed two complementary detection strategies:
\begin{itemize}
    \item \textbf{Frequent itemset-based detection:} This method employs the Apriori algorithm to identify repetitive connection patterns characteristic of fake nodes. However, it is prone to false positives, as dense legitimate social cliques can be misinterpreted as malicious frequent itemsets. 
    \item \textbf{Node degree-based detection:} This approach identifies anomalies by checking the consistency between the degree derived from LDP-perturbed vectors and the degree reported directly by users. While effective, its scope is limited to baseline attacks and fails to provide adequate protection against more sophisticated manipulation.
\end{itemize}

To counter attacks in~\cite{roy2025robust}, Chowdhury \emph{et al.}~\cite{roy2025robust} proposed the RRCheck and Hybrid protocols to exploit the natural redundancy of undirected graphs. In these protocols, each edge is reported independently by both its endpoints, allowing the aggregator to perform probabilistic consistency checks on the reports. The aggregator identifies fake users by flagging those who submit an excessive number of inconsistent edges. This mechanism effectively filters malicious data and ensures robust degree estimation for genuine users.

\subsubsection{\textbf{Open Problems: Defenses against Targeted Attacks.}}
$\bullet$ \textit{\textbf{Defense Evaluation Metrics for Targeted Attacks.}} \textcolor{black}{As summarized in Table~\ref{tab:metrics}, current evaluations of targeted defenses rely on a fragmented mix of global utility metrics (e.g., overall MSE) and target-specific metrics (e.g., Frequency Gain or Item Gain Ratio). Relying solely on global metrics creates a critical evaluation blind spot. The severe damage inflicted on a few target items is easily diluted by the vast majority of unaffected non-target items, leading to an overestimation of defense effectiveness. Conversely, exclusively utilizing target-specific metrics fails to capture the collateral damage inflicted by the defense mechanism. For instance, a defense might successfully suppress the frequency gain of a target item by aggressively filtering out suspicious users, but inadvertently distort the data distribution of innocent non-target items. Therefore, an urgent open problem is figuring out how to design a composite evaluation metric that jointly quantifies targeted threat suppression and global utility preservation, preventing cherry-picked evaluations and ensuring a holistic assessment of targeted defenses.}

$\bullet$ \textit{\textbf{The Privacy Cost of Detection-based Defenses.}} 
Most detection-based defenses against targeted attacks rely on analyzing granular user behaviors, such as report consistency across rounds~\cite{huang2024ldpguard} or specific reporting patterns~\cite{zhou2025fine}. Paradoxically, these mechanisms often require the aggregator to inspect user data more intrusively than standard LDP protocols intend, potentially leaking sensitive information about legitimate users who happen to exhibit outlier behaviors. An open challenge is to theoretically quantify the privacy cost of defense. Does the deployment of a targeted attack detection module inherently degrade the DP guarantees of the system? Designing privacy-preserving detection mechanisms that can identify malicious data without inspecting individual user histories remains a critical gap.

\subsection{Fine-grained Data Poisoning Defenses}
\subsubsection{\textbf{Defenses for LDP Mean and Variance Estimation.}}

In the context of fine-grained data poisoning against mean and variance estimation, Li \emph{et al.}~\cite{Li2023Finegrained} proposed a sampling-clustering defense strategy for LDP mean and variance estimation. The aggregator generates user subsets via sampling without replacement at a preset rate $r$ and computes the mean or mean square statistics for each subset. These statistics are then fed into the $k$-means algorithm for binary clustering. Relying on the assumption that genuine users constitute the majority, the framework identifies the larger cluster as legitimate and uses its reports for estimation, while discarding the smaller anomalous cluster. 
However, this method remains sensitive to the hyperparameter $r$.

Moving beyond task-specific heuristics, Li \emph{et al.}~\cite{Li2026LogLikelihood} proposed a unified Log-Likelihood Chain framework that exploits the intrinsic input-output correlation of LDP protocols. This method iteratively estimates the underlying distribution and reproduces LDP outcomes to form a log-likelihood chain, identifying attacks by analyzing the chain's stationarity and trend residuals. Crucially, this framework is task-agnostic. While it achieves superior performance in detecting stealthy fine-grained attacks in mean and variance estimation~\cite{Li2023Finegrained}, it also generalizes effectively to defend against attacks in frequency estimation~\cite{li2025mitigating,li2024robustness}, significantly outperforming the state-of-the-art zero-shot detection methods~\cite{li2024robustness}.

\subsubsection{\textbf{Defenses for LDP Streaming Protocols.}} To defend against fine-grained manipulation in streaming scenarios, Li \emph{et al.}~\cite{li2026fine} proposed a countermeasure integrating sampling-based anomaly detection with protocol consistency checks. The defense first partitions received user data into multiple subsets and estimates frequencies for each. It then employs the Isolation Forest algorithm~\cite{Liu2008IsolationForest} to detect and filter out anomalous estimates that exhibit high concentrations of fake users. Furthermore, exploiting the specific structure of adaptive streaming LDP protocols, the defense utilizes the Kolmogorov-Smirnov (KS) test to identify attacks by detecting statistical inconsistencies between these two internal estimation phases.

\subsubsection{\textbf{Open Problems: Defenses against Fine-grained Attacks.}}
$\bullet$ \textit{\textbf{The Computational Efficiency of the Defense.}} 
Fine-grained attacks are designed to be stealthy by mimicking legitimate distributions, making them difficult to detect via final estimates~\cite{sun2024ldprecover,sun2025georecover}. Current defenses have progressed from identifying statistical anomalies in collected data (e.g., Sampling-Clustering~\cite{Li2023Finegrained}) to verifying the protocol's input-output correlations (e.g., Log-Likelihood Chain~\cite{Li2026LogLikelihood}). However, the latter still relies on computationally intensive simulations to capture the attack traces. This raises a new question. Do there exist lightweight defenses that can fundamentally defend against fine-grained attacks? Discovering such defenses would allow for real-time detection without heavy overhead.

$\bullet$ \textit{\textbf{Distinguishability in Highly Heterogeneous Environments.}} 
Existing defenses against fine-grained attacks, such as sampling-clustering~\cite{Li2023Finegrained} or distribution-based chain verification~\cite{Li2026LogLikelihood}, typically rely on the assumption that malicious data exhibits statistical divergence from the majority of honest reports. However, in real-world deployments with non-IID data or long-tailed distributions, legitimate user data may naturally exhibit high variance or form minority clusters that mimic the statistical footprint of fine-grained attacks. This creates a critical dilemma: strict defenses may incorrectly filter out valuable minority data (false positives), while loose defenses allow subtle attacks to pass (false negatives). Consequently, an open challenge is to design context-aware defense mechanisms that can distinguish between natural statistical outliers arising from user heterogeneity and artificial deviations caused by poisoning, without compromising the privacy of atypical users.

\subsection{Open Problems in Data Poisoning Defenses}\label{Sec:Open Problems for Data Poisoning Defenses}

Apart from the open problems for each category of data poisoning defenses, here we present the open problems for the entire field of defenses against LDP poisoning.

$\bullet$ \textit{\textbf{Defenses for More Diverse Data Scenarios.}} A large number of data poisoning defenses are concerned with frequency estimation, defending against attacks proposed in~\cite{Cao2021poisonFE}. On the one hand, \textcolor{black}{many attack methods in other data scenarios have already been proposed} and lack effective countermeasures~\cite{Wu2022poisonKey,tong2024data,Li2023Finegrained}. How to design effective and reliable defense methods against existing attack methods in other data scenarios is still very challenging. On the other hand, even if the attacks in some data scenarios have not been proposed, some zero-shot~\cite{li2024robustness} or attack-agnostic~\cite{zhao2025attack} defense methods suitable for these data scenarios can still be proposed. How to design these effective zero-shot or attack-agnostic defenses remains an open question.

$\bullet$ \textit{\textbf{Universal Defense Framework.}} Most of the defense methods can only effectively defend against one category of attack among untargeted, targeted, and fine-grained attacks. However, in the real world, it is possible that multiple attackers use various categories of attacks to manipulate a certain LDP protocol. If the defense method can only defend against a certain category of attack, the LDP protocol may still be manipulated by other categories of attacks, thereby undermining its estimates. Thus, it is important to figure out how to design a universal defense framework for the three categories of attacks (untargeted, targeted, and fine-grained) to cope with all possible attack scenarios.

$\bullet$ \textcolor{black}{\textit{\textbf{Generality and Transferability of Defenses.}} A critical limitation of the current defense landscape is the lack of generality. To systematically analyze this, we evaluate existing defenses across two primary dimensions of specificity:
\begin{itemize}
\item \textit{Protocol-Specific:} A defense is considered protocol-specific if its design is strictly bound to a single LDP mechanism and cannot be generalized to other LDP mechanisms. Conversely, if a defense framework (e.g., LDPGuard~\cite{huang2024ldpguard}) can be widely applied to multiple mainstream protocols such as kRR, OUE, and OLH, it is not protocol-specific.
\item \textit{Task-Specific:} A defense is considered task-specific if its applicability is restricted to a single category of statistical tasks. For instance, a defense is task-specific if it can only be used for frequency estimation or mean estimation, but cannot be simultaneously applied to both.
\end{itemize}}

\textcolor{black}{As summarized in Table \ref{tab:generality}, the defense landscape is highly imbalanced. The vast majority of current defenses (e.g.,~\cite{huang2024ldpguard,sun2024ldprecover}) are rigidly task-specific, while others (e.g.,~\cite{zheng2024data}) are highly coupled to both specific tasks and protocols. Some works (e.g.,~\cite{cheu2021manipulation,zhao2025attack}) propose entirely new robust protocols from scratch rather than designing add-on defense modules for existing LDP mechanisms. However, deploying them incurs additional system migration costs. Universal defenses~\cite{li2024robustness,shuai2025poisoncatcher,Li2026LogLikelihood} that seamlessly transfer across diverse protocols and tasks remain rare.}
\textcolor{black}{Therefore, a significant open problem is how to systematically design \textit{protocol-agnostic} and \textit{task-transferable} defenses, shifting the paradigm from highly specific heuristics toward generalized security frameworks.}

\begin{table}[htbp]
%\vspace{-2mm}
%\color{blue}
\caption{\textcolor{black}{Generality of Defense Mechanisms}}\label{tab:generality}%\vspace{-2.5mm}
\footnotesize
\begin{center}
\renewcommand{\arraystretch}{1} 
\scalebox{0.9}{
\begin{tabular}{lcc}
\hline
\textbf{Defense Name} & \textbf{Protocol-Specific} & \textbf{Task-Specific} \\ \hline

HST/EST~\cite{cheu2021manipulation} & --- & \ding{55} \\
RobustLDP~\cite{zhao2025attack} & --- & \ding{55} \\
Tong \emph{et al.}~\cite{tong2024data} & \ding{55} & \ding{52} \\
Li \emph{et al.}~\cite{li2024robustness} & \ding{55} & \ding{55} \\
Zheng \emph{et al.}~\cite{zheng2024data} & \ding{52} & \ding{52} \\
He \emph{et al.}~\cite{he2025devil} & \ding{55} & \ding{52} \\
Cao \emph{et al.}~\cite{Cao2021poisonFE} & \ding{55} & \ding{52} \\
LDPGuard~\cite{huang2024ldpguard} & \ding{55} & \ding{52} \\
LDPRecover~\cite{sun2024ldprecover} & \ding{55} & \ding{52} \\
GeoRecover~\cite{sun2025georecover} & \ding{55} & \ding{52} \\
Li \emph{et al.}~\cite{li2025mitigating} & \ding{55} & \ding{52} \\
Yan \emph{et al.}~\cite{yan2023towards} & \ding{55} & \ding{52} \\
LDP-Purifier~\cite{wang2024ldp} & \ding{55} & \ding{52} \\
Song \emph{et al.}~\cite{song2023efficient} & \ding{55} & \ding{52} \\
GFD~\cite{wang2025gfd} & \ding{55} & \ding{52} \\
PoisonCatcher~\cite{shuai2025poisoncatcher} & \ding{55} & \ding{55} \\
Fine-filter~\cite{zhou2025fine} & \ding{55} & \ding{52} \\
Murakami \emph{et al.}~\cite{murakami2025augmented} & --- & \ding{52} \\
Wu \emph{et al.}~\cite{Wu2022poisonKey} & \ding{55} & \ding{52} \\
He \emph{et al.}~\cite{HeHuang-412} & \ding{55} & \ding{52} \\
Chowdhury \emph{et al.}~\cite{roy2025robust} & --- & \ding{52} \\
Li \emph{et al.}~\cite{Li2023Finegrained} & \ding{55} & \ding{52} \\
Li \emph{et al.}~\cite{Li2026LogLikelihood} & \ding{55} & \ding{55} \\
Li \emph{et al.}~\cite{li2026fine} & \ding{55} & \ding{52} \\

\hline
\multicolumn{3}{l}{\scriptsize \ding{52}: Yes \quad \ding{55}: No \quad ---: Proposes a new robust protocol rather than an add-on defense.} \\
\end{tabular}
}
\end{center}%\vspace{-3mm}
\end{table}

\section{Future Directions}\label{Sec:Research Challenges and Future Directions}

In this section, we present some possible future directions. 

\textit{\textbf{More Diverse Scenarios and Variants of Attack and Defense.}} From the perspective of the data scenario, existing studies mainly focus on attacks and defenses in the simple data scenarios like frequency estimation and mean/variance estimation, lacking systematic exploration for more complex scenarios as described in Sec.~\ref{Sec:Open Problems for Data Poisoning Attacks} and Sec.~\ref{Sec:Open Problems for Data Poisoning Defenses}. From the perspective of methodology, existing attacks can be classified into untargeted, targeted and fine-grained attacks, and existing defenses can be classified into defenses against each category of attacks. However, there still exist gaps between categories of attacks or defenses. For example, an attacker may want to manipulate the estimates of specific target items towards his preset values, without caring about other non-attack-target items. This ``fine-grained targeted" attack is not a targeted attack or a fine-grained attack since it neither manipulates the estimates away from the genuine values as in targeted attacks nor precisely manipulates the overall estimates as in fine-grained attacks. Thus, here we call for exploring more varieties of attacks and defenses beyond the three categories we have mentioned in this article.

\textit{\textbf{Threat Landscape of LDP Protocols.}} Existing studies~\cite{cheu2021manipulation,Cao2021poisonFE,Li2023Finegrained} have explored the LDP threat landscape under the parameter of privacy budget. However, LDP protocols, especially those in complex data scenarios, are often subject to coupled influences from multiple privacy parameters. In order to gain a deeper understanding of data poisoning attacks, it is essential to analyze the impact of each privacy parameter on attacks, obtaining a more comprehensive threat landscape of LDP protocols. As for defenses, it is still unclear what implications the threat landscape of LDP protocols has for the design of defense methods. What can be inferred from the current threat landscape of LDP protocols is only that the aggregator can deteriorate the effectiveness of untargeted and targeted attacks by setting a larger privacy budget or undermine the effectiveness of fine-grained attacks with a smaller privacy budget.

\textcolor{black}{\textit{\textbf{Metric Standardization and Unified Evaluation Benchmarks.}} As shown in Table \ref{tab:metrics}, current evaluations are highly fragmented, with studies adopting disjoint metrics ranging from intermediate detection rates (e.g., F1-score) to end-to-end utility (e.g., Frequency Gain). This lack of standardization makes it difficult to fairly benchmark defense robustness. For instance, defenses achieving high detection rates might aggressively filter genuine users, thereby undermining the utility of the protocol. This hidden cost is often uncaptured by metrics that strictly focus on fake user identification. Therefore, a crucial future direction is the establishment of a standardized evaluation benchmark for LDP protocols. A unified framework must simultaneously quantify 1) \textit{attack suppression}, 2) \textit{utility preservation}, and 3) \textit{privacy cost of defense}, enabling reproducible studies that holistically balance security, privacy, and utility.}

\textit{\textbf{Impact on Downstream Tasks.}} The published data of LDP protocols is often utilized in downstream tasks such as machine learning~\cite{zhang2018calm,zhang2021privsyn,hu2024sok}. However, there is no research on attacks and defenses that focuses on the impact of data poisoning on the downstream tasks of the LDP protocols. From the perspective of attack, it is not clear how much impact the data poisoning attack has on the downstream tasks of the LDP protocols. If the main goal of the attack is to compromise the downstream tasks of the LDP protocols, then how will the design concept of the attack differ from those of existing attacks? From the perspective of defense, it is necessary to find out whether the defense method can restore the estimates of LDP protocol while eliminating the impact of the attack on the downstream tasks of LDP protocol as much as possible.

\textit{\textbf{Cat-and-Mouse Games.}} Most of the threat models for data poisoning attacks assume that the aggregator takes no measures to defend against potential data poisoning attacks. This assumption was reasonable when the data poisoning attacks were first proposed. However, with diverse defense methods proposed, this assumption is no longer practical. It is necessary for threat models to assume that the aggregator can employ certain defense methods to prevent the estimates from being manipulated. Under this assumption, the attacker needs to design more powerful attacks to break the LDP protocols. To defend against such powerful attacks, the aggregator will design more reliable and effective defenses. Finally, the security of LDP protocols will be improved.

\textit{\textbf{Security Evaluation Standards of LDP Protocols.}} There is no doubt that data poisoning should be considered in the security evaluation of LDP protocols. The question is how much weight it should carry in the security evaluation of LDP protocols. Besides data poisoning attacks, there exist many other attacks against LDP protocols, like reconstruction attacks~\cite{gursoy2022adversarial,arcolezi2023risks,arcolezi2024revealing} and re-identification attacks~\cite{de2013unique,xiao2015protecting}. How to determine the weight of each attack in the security evaluation of LDP protocol, so as to comprehensively quantify the security of the protocol is an important problem.

\section{Conclusion}\label{Sec:Conclusion}

LDP has proven to be a valuable privacy protection paradigm across various data statistical tasks. Recently, data poisoning attacks have posed new security threats to these protocols. Modeling these attacks and designing effective defense mechanisms are critical topics in LDP research, which can enhance the reliability and strengthen the practicality of LDP protocols. This paper systematically reviews existing research in this field. We summarize progress by attack goal and targeted protocol, along with their corresponding defenses. Furthermore, we analyze the limitations of current attack and defense frameworks and propose directions for future research. We hope this survey serves as a valuable reference for researchers working on LDP security.

\bibliographystyle{IEEEtran}

\bibliography{reference}
\vspace{-3.9em}

\end{document}